\documentclass[pdflatex,sn-mathphys-num]{sn-jnl}

\usepackage{graphicx}%
\usepackage{multirow}%
\usepackage{amsmath,amssymb,amsfonts}%
\usepackage{amsthm}%
\usepackage{array}
\usepackage{mathtools}
\usepackage{mathrsfs}%
\usepackage[title]{appendix}%
\usepackage{xcolor}%
\usepackage{xr}
\usepackage{textcomp}%
\usepackage{manyfoot}%
\usepackage{booktabs}%
\usepackage{algorithm}%
\usepackage{algorithmicx}%
\usepackage{algpseudocode}%
\usepackage{listings}%
\usepackage{placeins}
\usepackage[T1]{fontenc}
\usepackage[utf8]{inputenc}

\graphicspath{ {./Images/} }
\usepackage{caption}

\usepackage[utf8]{inputenc}
\usepackage{tikz}

\theoremstyle{thmstyleone}%
\newtheorem{theorem}{Theorem}
\newtheorem{proposition}[theorem]{Proposition}%

\theoremstyle{thmstyletwo}%

\theoremstyle{thmstylethree}%
\newtheorem{definition}{Definition}%

\newtheorem{lemma}{Lemma}%
\newtheorem{corollary}{Corollary}%

\newcommand{\cores}{\mathcal{A}}
\newcommand{\hasse}{\mathcal{H}}
\newcommand{\orgs}{\mathcal{O}}
\newcommand{\nonflow}{\mathcal{NF}}

\begin{document}

\title[Article Title]
{Autocatalytic persistent subspaces as drivers of complexity in chemical flow networks}


\author[1,2]{\fnm{Deza} \sur{Amistas}}

\author[3]{\fnm{Irma} \sur{Lozada-Chávez}}

\author[3,4]{\fnm{Richard} \sur{Golnik}}

\author[2]{\fnm{Christoph} \sur{Flamm}}

\author*[5,1]{\fnm{Bashar} \sur{Ibrahim}}

\author*[1]{\fnm{Peter} \sur{Dittrich}}

\affil*[1]{\orgdiv{Department of Computer Science}, \orgname{Friedrich-Schiller University Jena}, \orgaddress{ \city{Jena}, \postcode{07737}, \country{Germany}}}
\affil[2]{\orgdiv{Institute for Theoretical Chemistry}, \orgname{University of Vienna}, \orgaddress{ \city{Vienna}, \postcode{1090},  \country{Austria}}}
\affil[3]{\orgdiv{Bioinformatics Group, Department of Computer Science}
  \orgname{Leipzig University}, \orgaddress{\street{H{\"a}rtelstra{\ss}e 16–18}, \postcode{D-04107} \city{Leipzig}, \country{Germany}}} 
\affil[4]{\orgdiv{Zuse School for Embedded and Composite Artificial Intelligence (SECAI)} \orgaddress{\orgname{Leipzig University}, \postcode{D-04107} \city{Leipzig}, \country{Germany}}}
\affil[5]{\orgdiv{Department of Mathematics \& Natural Sciences and Centre for Applied Mathematics \& Bioinformatics}, \orgname{Gulf University for Science and Technology}, \orgaddress{\city{Hawally}, \postcode{32093},  \country{Kuwait}}}

\affil[*]{ibrahim.b@gust.edu.kw or peter.dittrich@uni-jena.de}



\abstract{
Chemical organization theory refers to sets of species that warrant their own maintenance. Here, it is employed to characterize the behavioural complexity of chemical reaction networks (CRN) through \textit{persistent subspaces} (PS). We developed a framework and a tool to quantify the CRN's complexity as the maximum number of PSs over all possible inflow species under flow conditions. We show that PSs defined by at least one "non-trivial" organization are always stoichiometrically autocatalytic. Abstract and known CRNs analyzed with this approach showed a PS-complexity bounded to the total number of autocatalytic cores (AC) inside a network, regardless of their size. Simple weakly-reversible and self-replicators CRNs reach the expected lowest and highest PS-complexities, respectively. Instead, a CRN involving mutual catalysis reduces its PS-complexity by enabling higher-order organizations through ACs interactions. This is shown in the prebiotic Oro’s adenine synthesis, where HCN and formamidine generate at most second-order PSs through three ACs activated by NH$_{3}$.}




\maketitle

\section{Introduction}
\label{sec:introduction}  

The mathematical framework of the Chemical Reaction Network Theory (CRNT) provides a powerful method for predicting the dynamic behavior of chemical reaction networks (CRN) based mainly on their network attributes \cite{Feinberg2019, Feinberg1974}. However, evaluating the structural and dynamic complexities of a CRN is challenging because the word “complexity” itself can be based on different aspects of a network \cite{Morzy2017, Gershenson2025}. Complexity measures using entropy-based approaches \cite{Shannon1948} are the most prevalent in CRNT and chemical systems to analyze topological properties of CRNs, such as node degrees, distances, and subgraphs \cite{Renyi1961, Kolmogorov1968, Morzy2017}. These entropy-based measures, as the \emph{Shannon’s entropy}, rely on the concept of “information content” of a network and assume that uncertainty (or structural disorder of a network) is a non-decreasing function of the amount of available information required to transmit the description of the network structure \cite{Bonchev2003, Bonchev2005, Morzy2017, Gershenson2025}. Thus, the Shannon's entropy of a CRN is highest for fully random networks and low for highly ordered networks \cite{Morzy2017, Gershenson2025}.

A key aspect of understanding the complexity of CRNs lies in the identification of stable regions, called \textbf{persistent subspaces}, where certain molecular species and reaction pathways remain active over time \cite{Ibrahim2023, Peter2023}. Studies show that persistent subspaces play a crucial role in determining whether a system can exhibit multiple stationary states or maintain dynamic behavior \cite{Gnacadja2011, Perez2012}. Chemical Organization Theory (COT) \cite{Dittrich2007} offers a formal approach to analyzing the behavior of a CRN by identifying all possible sub-networks that can form persistent subsets of species called \textit{chemical organizations} \cite{Ibrahim2023, Peter2021, Peter2023}. An \textbf{organization} is a subset of molecular species that is both algebraically closed and self-maintaining \cite{Dittrich2007}. This implies that no reactions can produce molecular species outside of an organization (\emph{i.e.}, closure) and that all reactions can maintain all species present in the organization. The concept of \textit{organization} allows stability to emerge even within such a ceaseless flux of chemical transformations \cite{Heylighen2024}, typically through autocatalysis, an essential property for the self-sustaining and persistence of chemical systems \cite{Orgel2000,Kreyssig2012, Andersen2021}. Generally, \textbf{autocatalysis} refers to the chemical process in which a reaction product (or a reaction intermediate) also acts as a catalyst for its own formation, often leading to sigmoidal reaction profiles and exponential rate acceleration \cite{Andersen2021}. 

In CRNT, \textit{autocatalysis} is formalized as \textbf{stoichiometric autocatalysis} \cite{Blokhuis2020, Barenholz2017, Golnik2026c}, whereby an autocatalytic overall-reaction yields a net positive stoichiometric balance, which is required for exponential growth and self-amplification \cite{Blokhuis2020, Gagrani2024, Golnik2026a, Golnik2026b, Golnik2026c}. Stoichiometric autocatalysis has recently been extended to general CRNs consisting of reversible and irreversible reactions that may (or may not) involve \emph{explicit catalysis} \cite{Golnik2026b}, \emph{i.e.}, when a molecular species appears both as a reactant and as a product in the same balanced equation. Autocatalysis is recognized as a basis for self-organization, since out-of-equilibrium CRNs have the potential to display emergent and complex dynamical phenomena, such as bistability, periodic oscillations, deterministic chaos, and spontaneous formation of spatial patterns or waves \cite{Semenov2016, Schuster2019}. Recent theoretical advances are allowing the identification of minimal autocatalytic subnetworks within CRNs \cite{Hordijk2010, Barenholz2017, Liu2018, Blokhuis2020, Peng2022, Gagrani2024, Golnik2026a, Golnik2026b}. This is relevant because "minimal autocatalytic motifs" are considered central in explaining the emergence of self-replication dynamics in biological \cite{Kun2008, Barenholz2017, Siami2019} and prebiotic systems \cite{Blackmond2009, Hordijk2010, Kreyssig2012, Liu2018, Ameta2021}.

A unified theory of autocatalysis is still lacking \cite{Blokhuis2020, Golnik2026c}, as many forms of autocatalysis are being recognized \cite{Hordijk2017, Liu2018, Blokhuis2020, Andersen2021, Golnik2026a, Golnik2026b, Golnik2026c}, and an exhaustive detection of autocatalysis in CRNs is an NP-complete problem \cite{Andersen2012, Weller2020, Kosc2025}. It is also important to note that not all dynamical instability in chemical networks arises from autocatalysis, given that also minimal unstable cores (\emph{i.e.}, Hurwitz-unstable) can induce oscillations and superlinear growth through negative and non-autocatalytic positive feedback in CRNs endowed with monotone kinetics that exhibit sufficient degrees of parameter freedom \cite{Vassena2024}. However, only true autocatalytic cycles can persist in the face of degradation in open systems, where a steady flow of "food molecules" and the release of "waste molecules" are ensured \cite{Orgel2008, Blackmond2009, Peng2020, Peng2022}. Thus, matter exchange with the environment must also be considered when modeling and measuring the complexity of \textit{open chemical systems} \cite{Feinberg1974, Peng2022, Galanics2023}; so that the inflow and outflow of one or more molecular species can be supplied or removed from the system in a particular time and manner for each case. Previous research has explored the role of multistationary regions in complex and open reaction networks, emphasizing how the steady states of smaller and stoichiometrically independent sub-networks influence long-term behavior \cite{Joshi2013, Shiu2018, Hernandez2023}.

The COT framework has been increasingly used for modeling self-sustaining systems in a wide spectrum of fields, including biochemistry, chemical computing, synthetic biology, and the origin of life \cite{Heylighen2024}. Building on the COT approach, we introduce here a new method for measuring the complexity of a CRN by the maximum number of combinations of different molecular species producing organizations that are able to persist under flow conditions. We provide an algorithm to compute all combinations of potentially persistent species. Inspired by Shannon's entropy \cite{Shannon1948}, we then take the logarithmic base 2 of the maximum number of organizations to obtain a measure of network complexity in unit bits. Our measure of network complexity, which we refer to as \textbf{persistent subspace complexity}, indicates the maximum number of bits that can be stored in the qualitative set of molecular species capable of forming persistent organizations under flow conditions. We further assessed how such a complexity measure is influenced by the relationship between organizations and stoichiometric autocatalysis under flow conditions. We demonstrate that a "non-trivial" organization always contains an autocatalytic core (AC). Our framework also endorses a hierarchical structure of the persistent subspace complexity given by the gain of at least a new AC with every higher-order level of organizations. We applied our methods to several abstract models and the prebiotic Oro’s adenine-synthesis model, showcasing networks with low and high subspace complexity.

\section{Preliminaries}
\label{sec:preliminaries}    

We begin by introducing the basic concepts and notation used throughout this paper in the context of CRNs.

\subsection{Chemical Reaction Network}
\label{subsec: reaction network}

\begin{definition}
A set $A$ is a collection of elements such that $a \in A, mult(a) = 1,$ while a multiset $B$ is a collection of elements such that $b \in B, mult(b) \geq 1.$ Given a collection $C$, we denote the set of all multisets with elements from $C$ as $P_{mult}(C).$ \\
\end{definition}

\begin{definition}
A reaction network is a pair $(M,R)$ where $M$ is a set of molecular species and $R$ is a set of reactions $R \subseteq P_{mult}(M) \times P_{mult}(M).$ \\
\end{definition}

\begin{definition}\label{def:complex}
Let $M$ be a set of molecular species and $R$ be a set of reactions. Then $(l,r)\in R$ where $l, r  \in P_{mult}(M)$. We represent $(l,r)\in R$ as $l \rightarrow r$ and call $l$ and $r$ the left-hand side and right-hand side of the chemical reaction, respectively. \\
\end{definition}

The left-hand side and right-hand side of chemical reactions can also be written as $\sum \limits_{m \in M} l_m m \rightarrow \sum \limits_{m \in M} r_m m,$ where $l_m, r_m \in \mathbb{N}_{0}$ are the multiplicity of molecule $m$ in $l$ and $r$, respectively. \\


\textit{Complexes} in a CRN represent non-negative linear combinations of species that appear on either $l$ or $r$ sides of a reaction arrow. The connected complexes of a network are called "linkage classes". Thus, two complexes within a network are linked together if there is a reaction between them, and they are in the same \textit{linkage class} if there is a finite sequence of reactions between them \cite{Feinberg1979, Deng2011}. \\

\begin{definition}\label{def:RsetA}
The support and products of a reaction $\rho\coloneqq(l,r)$, represented by $\rho$, given a network $(M,R)$ are defined as:
$supp(\rho) \coloneqq \{m \in M | l_m>0\},   prod(\rho) \coloneqq \{m \in M | r_m>0\} $, respectively. \\
\end{definition}

Given a reaction network $(M,R)$ and a set of molecular species $A \subseteq M$, the set of possible reactions given $A$ is defined as:
\begin{align*}
R_A:&= \{\rho \in R \;|\; supp(\rho) \subseteq A\}.
\end{align*}

Intuitively, $R_A$ denotes the reactions that can occur given the molecular species of the set $A$. \\

\begin{definition}
The directly produced set $dirprod(A)$ is a set of molecules that contains those molecules that can be generated from $A$ by a single reaction, that is:
\[dirprod(A) \coloneqq \bigcup\limits_{\rho \in R_A} prod(\rho).\]
\end{definition}

\begin{definition}
The stoichiometric matrix $S =(s_{m, \rho})$ of a reaction network $(M, R)$ is an $|M| \times |R|$ matrix, where each element $s_{m, \rho}$ denotes the net production of molecule $m$ in reaction $\rho$. Formally, 
\[S \coloneqq (s_{m, \rho}) \coloneqq (r_m - l_m), \quad \text{for all} \quad m \in M, \rho=(l, r) \in R.\]
\end{definition}

\subsection{Chemical Organization Theory}
\label{subsec: organisation theory}

We now define an \textit{organization} of a CRN as established by Dittrich and di Fenizio \cite{Dittrich2007}, which serves as the theoretical basis for our method. \\

\begin{definition}\label{def:closure}
    Given a reaction network $(M,R)$, a subset $A \subseteq M$ is \textbf{closed} if \textit{dirprod(A)} $\subseteq A$. If $A$ is not closed, we define its \textbf{closure}, denoted by $\overline{A}$, as the smallest closed set that contains $A$ as a subset. It can be obtained by iteratively applying the direct production operator until no new molecules appear:
    \[
    A_0 \coloneqq A, \qquad A_{i+1} \coloneqq A_i \cup dirprod(A_i), \qquad  \bar{A} \coloneqq \bigcup_{i=0}^{\infty} A_i.
    \]
\end{definition}

\begin{definition}\label{def:self-maintenance}
    Given a reaction network $(M,R)$ and its stoichiometric matrix $S$, a subset $A \subseteq M$ is \textbf{self-maintaining}, if there exists a flux vector $\nu = (\nu_\rho), \rho \in R$ such that:
    \begin{enumerate}[i.]
        \item $\nu_\rho = 0$ for $\rho \notin R_A,$
        \item $\nu_\rho > 0$ for $\rho \in R_A,$ and
        \item $(S\nu)_m \geq 0$ for $m \in A.$
    \end{enumerate}
\end{definition}

Note that multiplying $S$ with $\nu$ results in a vector containing the net production rate for each molecule $m \in M $ given $v$. Intuitively, a set of molecules $A$ is self-maintaining if all reactions that belong to $R_A$ can occur at a certain strictly positive rate (condition 2 of Def.~\ref{def:self-maintenance}) while none molecule of $A$ decays (condition 3 of Def.~\ref{def:self-maintenance}). \\

\begin{definition}\label{def:organisation}
    Given a reaction network $(M, R)$, a set $O \subseteq M$ is an \textbf{organization} if $O$ is closed and self-maintaining. 
    We denote the set of all organizations of the reaction network as $\mathcal{O}((M, R))$. \\
\end{definition}

\begin{definition}\label{def:reactive-org}
    An organization $O \in \mathcal{O}((M,R))$ is \textbf{reactive} whenever the following two conditions hold:
    \begin{enumerate}[i.]
        \item $|O|>1$ and
        \item $P_{mult}(O) \times P_{mult}(O) \cap R \neq \emptyset$.
    \end{enumerate}
   Otherwise, it is called a \textbf{non-reactive organization}.\\
\end{definition}

Definition \ref{def:reactive-org} implies that a reactive organization is an organization containing at least two distinct species that satisfy the reactant and product set of at least one of the reactions.

An overall input or output of resources entering or exiting the network can be represented as reactions working on the empty set ($\emptyset$), which by definition is a subset of $M$. We represent an \textbf{inflow} of molecule $a$ into the network by a reaction $(\emptyset \rightarrow a)$. Similarly, we represent an \textbf{outflow} of molecule $b$ from the network by a reaction $(b \rightarrow \emptyset)$. The only requirement is that $a$ and $b$ maintain a non-negative concentration in the network.\\

\begin{definition}\label{def:inflow-I}
    Given a reaction network $(M,R)$ and a set $I\subseteq M,$ called the inflow set, we generate a new reaction network $(M, R_I')$ referred to as the \textbf{reaction network with inflow I}, $R_I' \coloneqq R \cup \{(\emptyset \rightarrow a) | a \in I\}$. \\
\end{definition}

\begin{definition}\label{def:RNFlow}
    Given a reaction network with inflow $I$, $(M,R_I')$, we generate a new reaction network $(M, R_I'')$ referred to as the \textbf{reaction network with inflow I under flow conditions}, $R_I'' \coloneqq R_I' \cup \{b \rightarrow \emptyset)|b \in M\}.$ \\
\end{definition}

Therefore, $R_I''$ denotes the reactions of the original network plus the reactions for the inflow of $I$ and the outflow of all molecules. Note that considering a network under flow is equivalent to replacing condition 3 in Definition \ref{def:self-maintenance} by $(Sv)_m > 0,$ which forces all molecules of an organization to be net-produced.

\section{Results}

\subsection{Persistent subspace complexity}
\label{sec:new_methods}

We propose a new complexity measure that evaluates the structural "richness" of a reaction network on the basis of the number of persistent subspaces that are possible to exist under fixed flow conditions. We focus on flow conditions because, in such systems, species must be actively overproduced  to persist.\\

\begin{definition}\label{def:complexity}
    Given a reaction network $(M,R)$, its \textbf{persistent subspace complexity $C(M,R)$} is defined as: 
    \[C(M,R) \coloneqq log_2\Big(\max_{I \subseteq M} | \mathcal{O}((M,R_I''))|\Big) \text{ bits},\]
    where $\mathcal{O}((M,R_I''))$ is the set of organizations of the reaction network with inflow set $I$ under flow conditions $(M, R_I'')$. \\
\end{definition}

The complexity of a network under flow is measured by the maximum number of bits required to distinguish distinct organizations within it. 

A network with no cycle has only one organization under flow and thus its complexity measure is zero ($log_2(1) = 0$) \cite[Cor.~1]{Kreyssig2012}.  Thus, for the empty reaction network $(\emptyset, \emptyset)$, the complexity measure is zero as well. For $\max_{I \subseteq M} | \mathcal{O}((M,R_I''))| = 2$ organizations, at least $1$ bit of information is needed to distinguish the two organizations from each other. Therefore, the larger the number of organizations that a network under flow has, the more information is required to identify such organizations, and thus the higher its measure of persistent subspace complexity. An analogous definition for the complexity measure in non-flow networks $C(M,R)_{\nonflow}$ is provided in Def.~1 in the Supplement.

In order to compute $C(M,R)$ under flow conditions, we determine the organizations that are formed by each set of molecules when treated as an inflow. We may first observe that the set of inflow species $I$ is always a subset of any organization in $(M, R''_I)$.\\


\begin{lemma}\label{lem:ISubsetO}
    Let $(M,R''_I)$ be a reaction network under flow with inflow set $I$ and $O\in\mathcal{O}(M,R''_I)$. Then $I\subseteq O$.
\end{lemma}
\begin{proof}
    Let $O\in \orgs((M, R''_I))$. Since $O$ is closed and $\emptyset \subseteq O$, the set of products satisfies $\text{prod}(r) \subseteq O$ for all inflow reactions $r$.
\end{proof}

Interestingly, we only need to consider the closed sets as potential inflows, because a non-closed set does not yield a unique organization. Indeed, the smallest organization that forms from any inflow is always the closure of that inflow. This means that when an inflow is a closed set, the next higher organization that may form would be a larger closed set that contains it. \\

\begin{proposition}\label{prop:min_org}  
    Given a reaction network under flow $(M, R_I'')$ with inflow set $I$, the minimum organization is:
    \[
    \min_{\subseteq} \  \mathcal{O}((M, R_I'')) = \overline{I},
    \] 
    where $\overline{I}$ is the closure of ${I}$.
\end{proposition}

\begin{proof}
Let $\bar I$ denote the closure of the inflow set $I$. By Def.~\ref{def:closure}, $\bar I$ is the smallest closed set containing $I$. Hence, every organization containing $I$ must also contain $\bar I$, which is satisied for every $O\in\mathcal{O}((M, R''_I))$ by Lemma~\ref{lem:ISubsetO}. Since inflow reactions $(\emptyset \rightarrow a)$ are added for all $a\in I$, every species in $I$ is continuously supplied, while species in $\bar I\setminus I$ can be generated through reactions whose reactants belong to $\bar I$.
By Def.~\ref{def:RsetA},
\[ 
R_{\bar I} = \{\rho \in R \mid \operatorname{supp}(\rho) \subseteq \bar I\}.
\]
For every $\nu_\rho > 0, \rho\in R_{\bar I}$, the fluxes of the inflow reactions can be chosen sufficiently large to compensate for the consumption of species in $\bar I$. Thus, there exists a flux vector $\nu$ such that satisfies conditions 1.-3. of Def.~\ref{def:organisation}.

Therefore, $\bar I$ is self-maintaining by Def.~\ref{def:self-maintenance}.
Since $\bar I$ is both closed and self-maintaining, it is an organization. Moreover, since $\bar I$ is the smallest closed set containing $I$, it is the minimum organization containing the inflow set $I$. Therefore, in a flow system, the minimum organization is a closed set, which is the closure of the inflow.
\end{proof}

We can then directly conclude the following:\\

\begin{corollary}\label{cor:ClosureInflow}
    Let $(M,R''_I)$ be a reaction network under flow with inflow set $I$. Then every $O\in\mathcal{O}(M,R''_I)$ satisfies $I\subseteq \bar{I}\subseteq O$.\\
\end{corollary}

\begin{definition}\label{def:trivial-org}
    The minimum organization that may form under flow is called \textbf{trivial organization}, which is the closure of the inflow as stated in Proposition \ref{prop:min_org}. If an organization is not trivial, then it is called a \textbf{non-trivial organization.\\}
\end{definition}

We may remark that \textit{trivial} is a property that is determined by the inflow set. The identical set of species can form a non-trivial organization under a certain inflow, while it is trivial under a different inflow. In particular, an organization $O\in\orgs((M, R''_I))$ is trivial if and only if $O =\bar{I}$. While trivial organizations can be reactive or non-reactive, non-trivial organizations are always reactive. \\

\begin{lemma}\label{lem:NonTrivReac}
    Each non-trivial organization is reactive.
\end{lemma}
\begin{proof}
    Assume indirectly a non-trivial organization is not reactive. Then none of its species is produced by a reaction that is not an inflow reaction. However, all its species have positive outflow, requiring that each species is supplied by an inflow to satisfy self-maintenance, which directly implies that the organization has to be trivial.\\
\end{proof}

The subset relation induces a partial order $\preceq$ on the set of organizations under a fixed inflow. In particular, for a reaction network under flow $(M, R''_I)$ with inflow set $I$ and two organizations $O_1, O_2\in \mathcal{O}(M, R''_I)\eqqcolon \mathcal{O}$, we define $O_1\preceq O_2$ if and only if $O_1\subseteq O_2$. This allows to construct a directed acyclic graph (DAG) $G=(\mathcal{O}, E), E\coloneqq \{(O_1, O_2) \ | \ O_1\subsetneq  O_2\}$, where edges encode true subset relationships. The unique root of the DAG is the trivial organization $\bar{I}$ and the transitive reduction (removal of all shortcuts) of $G$ forms the \textbf{Hasse diagram $\hasse(\mathcal{O})$} of the set of organizations $\mathcal{O}$. An organization $O\in\mathcal{O}$ is said to be of $k$-th order if the path from $\bar{I}$ to $O$ is of length $k$. In particular, $\bar{I}$ is of $0$-th order, while all $O\in\mathcal{O}$ with $\bar{I} \subsetneq O$ and no $O'\in\mathcal{O}$ such that $O'\subsetneq O$ are of $1$-st order. \textbf{All non-trivial organizations are of non-zero order.}\\

\begin{lemma}\label{lem:min_max_org}
Let $(M,R_I'')$ be a reaction network with $|M| = n$ molecules, and let
$\mathcal{O}((M,R_I''))$ be its set of organizations. Then
\[
  1 = |\mathcal{O}((\emptyset,\emptyset))|
    \;\le\; |\mathcal{O}((M,R_I''))|
    \;\le\; 2^{|M|} = 2^n.
\]
\end{lemma}
\begin{proof}

Every non-empty flow system has at least one organization (the closure of the inflow), while $\mathcal{O}((M,R_I'')) \subseteq \mathcal{P}(M)$, where $\mathcal{P}(M)$ is the power set of $M$, implies $|\mathcal{O}((M,R_A''))| \le |\mathcal{P}(M)| = 2^{n}$.    
\end{proof}

Note that for a reaction network that contains a catalyst and a substrate molecule in the reactions, then $max|\mathcal{O}((M,R_I''))| \leq 2^{n-s}$, where $n$ is the total number of molecules in the network and $s$ is the number of different substrate molecules. This is the case because all catalytic reaction subsets that need this substrate for a reaction to take place must also contain the substrate to qualify as an organization. We further illustrate the upper and lower bounds for networks with such a property by providing examples of these extreme cases in the Applications Section~\ref{model:empty}.\\

\begin{lemma}\label{lem:complexity_closed}
    In Definition \ref{def:complexity}, it suffices to consider \textbf{closed} subsets $I$.  
    That is, 
    \[
    C(M,R) = \log_2\Big(\max_{\substack{I \subseteq M \\ I \text{ is closed}}} |\mathcal{O}((M, R_I''))|\Big).
\]
\end{lemma}

\begin{proof}
Assume there is an organisation $O\in \mathcal{O}((M,R''_I)): O\notin \mathcal{O}((M,R''_{\bar{I}}))$. According to Proposition~\ref{prop:min_org}, $O\neq \bar{I}$ and, thus, with Cor.~\ref{cor:ClosureInflow} we have $\bar{I}\subsetneq O$, which directly implies that $O\in \mathcal{O}((M,R''_{\bar{I}}))$.
\end{proof}

We emphasized these cases in the network analysis of the examples for cross-linked catalysis \ref{model:mutual_catalysis} and the prebiotic synthesis of adenine \ref{model:Oro}, where subsets that are not closed do generate exactly the same organization with their corresponding closure. \\

\subsection{Autocatalytic organizations under flow}
\label{subsec:autocatalysis}

COT focuses on the connections between stationary states and the topological and stoichiometric properties of a CRN \cite{Kreyssig2012}. Autocatalysis, similarly to COT, considers subsystems of a CRN that are able to sustain their own constituents \cite{Andersen2021}. Pioneering work by Kreyssig et al. \cite{Kreyssig2012} showed that positive feedback for the semi-self-maintaining or (semi-)organizations is provided by cycles (see Defs. 2 and 3 in Supplement), which can lead to positive stable states. However, a direct connection between organizations and autocatalysis has not been formally assessed yet. We describe next the relationships found in this work among organizations, stoichiometric autocatalysis, and persistent subspace complexity.

Recently, Blokhuis et al. \cite{Blokhuis2020} developed a mathematical well-defined notion of \emph{stoichiometric autocatalysis} in non-ambiguous CRNs, where explicit catalysis is absent and each reaction is considered reversible, that is aligned with the IUPAC definition of an autocatalytic reaction. This framework has been generalized to account also for CRNs with reversible and irreversible reactions including explicit catalysts \cite{Golnik2026b}, and inspired the design of algorithms that identify stoichiometric autocatalytic subsystems \cite{Gagrani2024, Golnik2026a, Golnik2026d, Golnik2025}. Based on this foundation, we use terminology from Golnik et al. \cite{Golnik2026b, Golnik2026c} to define \emph{stoichiometrically autocatalytic subsystems in CRNs with explicit catalysis} as follows. \\

\begin{definition}[Golnik et al. \cite{Golnik2026b}] \label{def:autocat_sub}
    A reaction network $(M, R)$ is (stoichiometrically) \textbf{autocatalytic} if it contains a subnetwork $(M',R')$, where $M' \subseteq M, R' \subseteq R$, such that:
    \begin{enumerate}
        \item $(M',R')$ is \textbf{well-formed}, i.e. $\forall \; r \in R' \; \exists \; m_1 \in supp(r) \text{ and } m_2 \in prod(r) \; | m_1, m_2 \in M'$ and
        \item the stoichiometric submatrix $S'=S[M',R']$ is \textbf{semipositive}, i.e. $\exists \; v > 0 \; | S'v > 0$. \\
    \end{enumerate} 
\end{definition}

A reaction network $(M, R)$ that contains an autocatalytic subnetwork $(M',R')$ is called \textit{stoichiometrically autocatalytic}. Therefore, we call the subnetwork $(M', R')$ that satisfies both conditions, (1) well-formed (\emph{i.e.}, each reaction in $R'$ has reactant(s) and product(s) in $M'$) and (2) semipositivity ($S'v>0$), a stoichiometrically autocatalytic subnetwork or simply an \textbf{autocatalytic subnetwork}. \\

\begin{definition}[Golnik et al. \cite{Golnik2026b}]\label{def:autocat_core}
    An autocatalytic subnetwork $(M', R')$ is an \textbf{autocatalytic core} if it does not contain a strictly smaller autocatalytic subnetwork with the properties of Definition \ref{def:autocat_sub}. \\
\end{definition}

Defs.~\ref{def:self-maintenance} and \ref{def:autocat_sub} reveal that organizations and autocatalytic subsystems share closely related properties. Organizations, on the one hand, are self-maintained $(S\nu\geq 0)$, while autocatalytic subsystems require with semipositivity $(S'v>0)$ a stronger notion of sustainability. In CRNs under flow, the subnetwork $(O,R_O)$, formed by an organization $O$ and all reactions that are realizable from it $(R_O)$, can achieve semipositivity upon removal of all outflow reactions from $R_O$. On the other hand, organizations are closed sets of species (Def.~\ref{def:closure}). All reactions in $R_O$, apart from the inflow and outflow, have a reactant and a product in $O$, thereby satisfying property $(1)$ of Def.~\ref{def:autocat_sub}. Well-formedness can thereby be obtained by removing inflow and outflow reactions from $R_O$, albeit by potentially losing semipositivity due to insufficient supply into the network. It is therefore intuitive to investigate under which conditions an organization is stoichiometrically autocatalytic.

Although autocatalytic subsystems can form more complicated structures \cite{Golnik2026a}, they are closely related to (hyper-)cycles \cite{Eigen1977, Barenholz2017}. \textit{Cycles} of species that are connected by reactions (see Def.~3 in Supplement), in turn, are prevalent in non-trivial organizations of CRNs under flow \cite{Kreyssig2012}. In such networks in particular, every non-trivial organization contains at least one cycle that is absent from each of its proper lower-order organizations. Nevertheless, not every network under flow containing a cycle also contains an AC, as the following example shows.


\begin{minipage}[c]{0.5\textwidth}
    \begin{equation*}
        \begin{split}
            M &\coloneqq \{m_1, m_2\} \\
            I &: = \{m_1\} \\
            R &\coloneqq \{r_3, r_4\} \\
            R_I &\coloneqq \{r_1, r_2\} \\
            \end{split}
        \end{equation*}        
    \end{minipage}%
    \hfill%
    \begin{minipage}[c]{0.5\textwidth}
        \begin{equation}\label{ex:TrivNonAutocatalytic}
            \begin{split}
                r_1&: \emptyset \rightarrow m_1 \\
                r_2&: m_1 \rightarrow \emptyset \\
                r_3&:  m_1 \rightarrow m_2 \\
                r_4&: m_2 \rightarrow m_1 \\
                r_5&: m_2 \rightarrow \emptyset 
            \end{split}
        \end{equation}        
    \end{minipage}
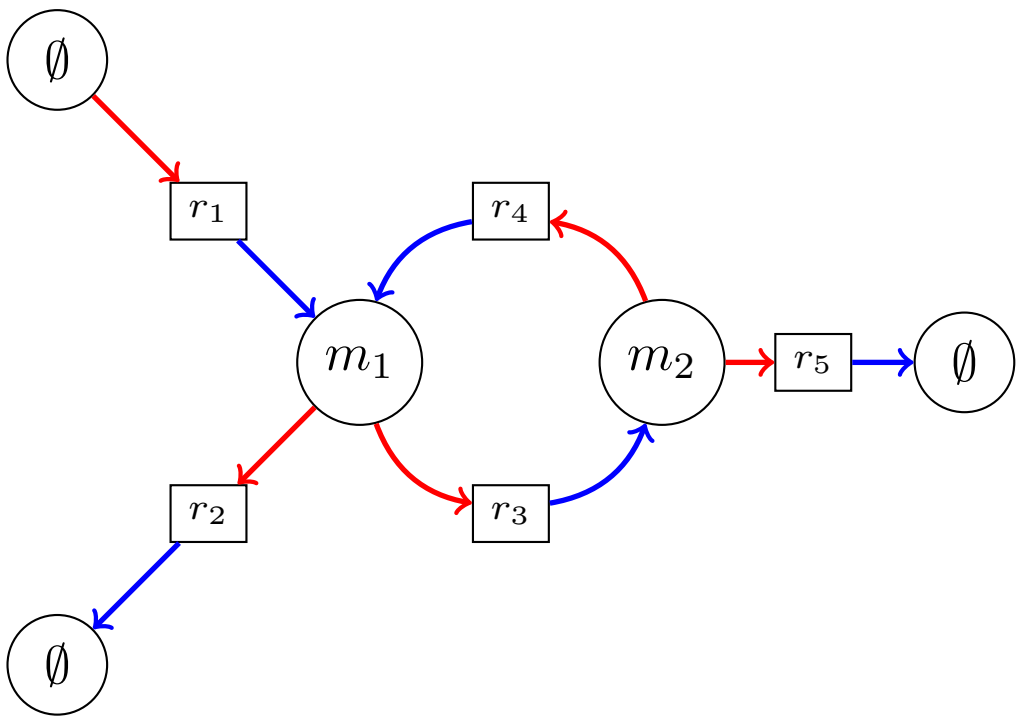
\begin{figure}[htb]
    \centering
    \begin{tikzpicture}
        \node[draw, circle] (s) at (0,0) {$\emptyset$};
        \node[draw, circle] (d1) at (0,-4) {$\emptyset$};
        \node[draw, circle] (m1) at (2,-2) {$m_1$};
        \node[draw, circle] (m2) at (4,-2) {$m_2$};
         \node[draw, circle] (d2) at (6,-2) {$\emptyset$};

            \node[draw, rectangle, font=\footnotesize\bfseries] (r1) at (1,-1) {$r_1$};
            \node[draw, rectangle, font=\footnotesize\bfseries] (r2) at (1,-3) {$r_2$};
            \node[draw, rectangle, font=\footnotesize\bfseries] (r3) at (3,-3) {$r_3$};
            \node[draw, rectangle, font=\footnotesize\bfseries] (r4) at (3,-1) {$r_4$};
            \node[draw, rectangle, font=\footnotesize\bfseries] (r5) at (5,-2) {$r_5$};

            \draw[->, red, line width=1pt] (s) to (r1);
            \draw[->, blue, line width=1pt] (r1) to (m1);
            \draw[->, red, line width=1pt] (m1) to (r2);
            \draw[->, blue, line width=1pt] (r2) to (d1);
            \draw[->, red, line width=1pt] (m1) to [bend right = 30] (r3);
            \draw[->, blue, line width=1pt] (r3) to [bend right = 30] (m2);
            \draw[->, red, line width=1pt] (m2) to (r5);
            \draw[->, blue, line width=1pt] (r5) to (d2);
            \draw[->, red, line width=1pt] (m2) to [bend right = 30] (r4);
            \draw[->, blue, line width=1pt] (r4) to [bend right = 30] (m1);
        \end{tikzpicture}
    \caption{Depiction of the bipartite graph of the reaction network specified in Eq.~\eqref{ex:TrivNonAutocatalytic}, mapping molecules ($m_1, m_2, ..., m_k$), reactions ($r_1, r_2, ..., r_k$), inflow ($\emptyset \rightarrow a$) and outflow ($b \rightarrow \emptyset$) sets. The red arrows represent reactants while the blue arrows represent products. Molecules that are consumed and produced more than once are labeled with the respective stoichiometry next to the corresponding arrows. Note that bipartite graphs specified in Fig.~\ref{fig:TrivCores} and \ref{fig:NonTrivTwoCores} follow the same symbology.}
    \label{fig:ExTrivNonAutocatalytic}
\end{figure}

An illustration of this network is shown in Fig.~\ref{fig:ExTrivNonAutocatalytic}. Indeed, the only organization of this network containing the inflow set $I$ is $O\coloneqq\{m_1, m_2\}$, a trivial organization. None of the subnetworks in $(M, R''_I)$ is autocatalytic, as the stoichiometric submatrix of the only well-formed sub-network $(\{m_1, m_2\}, \{r_3, r_4\})$ is not semipositive. However, if the reaction network encodes a hierarchical structure of organizations, there is always an AC. 

\begin{lemma}\label{lem:org_and_cores}
Let $(M,R''_I)$ be a reaction network under flow with inflow set $I$ and $O_1, O_2  \in \orgs((M,R''_I))$ such that $I \subseteq O_1 \subsetneq O_2$. Then $(O_2\setminus O_1, R_{O_2} \setminus R_{O_1})$ contains an autocatalytic core.
\end{lemma}

\begin{proof} 
Let $P = O_2 \setminus O_1$, and $R(P)\coloneqq\{r \in R_{O_2} | \; \exists \; x \in P \; s.t. \; x \in \; supp(r)\}.$
\\
First, since $O_1\subsetneq O_2$, $P\neq \emptyset$. Then there is $x\in P$ which is not a product of any reaction in $O_1$ since otherwise $x\in O_1$. Self-maintenance of $O_2$ further implies that there is a reaction $r\in R(P)$ such that $s^+_{xr}>0$. Thus $R(P)\neq \emptyset$. Since $O_2$ is an organization, then there exist $v>0$ such that $S[O_2, R_{O_2}]v\geq 0$, which implies that $S[P, R_{O_2}]v\geq 0$. By definition, $R(P)\subseteq R(O_2)$ and $R_{O_2}\setminus R(P) \subseteq R_{O_1}$. As $O_1$ is closed, there is no $r\in R_{O_1}$ that has a product in $P$, and therefore $S[P, R(P)]v_{R(P)}\geq 0$, where $v_{R(P)}$ encodes only reactions from $R(P)$. Removing all outflow reactions from $R(P)$ then yields
\begin{equation}\label{eq:semPos}
S'v'=S[P, R(P) \setminus  R_{out} ]v' >  0,  
\end{equation}
implying that $S'$ is semipositive.
By definition, each reaction in $R(P)$ has a reactant in $P$. Let $R^* \subsetneq R(P)$ be those reactions for which $\text{prod}(r) \subseteq O_1$. 

Since $O_2$ is closed and there are no outflow reactions in $R(P) \setminus (R_{out} \cup R^*)$, each reaction in $R(P) \setminus (R_{out} \cup R^*)$ also has a product in $P$. 
Thus, $(P, R(P) \setminus (R_{out} \cup R^*))$ is well-formed. In addition, removing reactions that have only products in $O_1$ does not destroy semipositivity of Eq.~\ref{eq:semPos}, i.e. $S''v''=S[P, R(P)\setminus (R_{out}\cup R^*)]v''>0$.\\
Therefore, $(P, R(P)\setminus (R_{out}\cup R^*))$ is stoichiometrically autocatalytic and thereby contains an AC.
\end{proof}

Lemma~\ref{lem:org_and_cores} directly yields the following result.\\

\begin{corollary}\label{cor:NonTrivCore}
    Any non-trivial organization of a reaction network under flow contains an AC.\\
\end{corollary}

The existence of an AC implies the existence of a cycle \cite{Golnik2026a} in the sense of Kreyssig et al. \cite{Kreyssig2012} and thereby generalizes \cite[Cor.~1]{Kreyssig2012}. As previously shown in Fig.~\ref{fig:ExTrivNonAutocatalytic}, the inverse does not necessarily hold: not every network under flow containing a cycle or an organization contains an AC. In addition, the number of ACs of an organization grows with the level-order in the Hasse diagram $\hasse(\orgs)$. Thus, a consequence of Lemma~\ref{lem:org_and_cores} is that a higher-order organization differs pairwisely from each of its direct lower-order organizations by at least one unique AC.\\

\begin{corollary}\label{cor:SubOrgCores}
    Let $(M,R''_I)$ be a reaction network under flow with inflow-set I and $O_1,O_2\in\mathcal{O}(M, R''_I)$ with sets of autocatalytic cores $\cores_1$ and $\cores_2$, respectively. If $O_1\subsetneq O_2$, then $|\cores_1|<|\cores_2|$.\\
\end{corollary}

Given organizations with ACs, those of first-order therefore contain at least one AC, while those organizations of second-order contain at least two ACs, etc. As the height of $\hasse(\orgs)$ for a network under flow limits the persistent subspace complexity, its number of ACs do so as well. \\

\begin{corollary}\label{cor:bound}
    Let $(M, R''_I)$ be a reaction network under flow with inflow set $I$ and $\cores$ the set of ACs in $(M, R''_I)$. Then $C(M, R)\leq |\cores|$.\\
\end{corollary}

\begin{figure}[htb]
    \begin{minipage}[c]{0.5\textwidth}
        \begin{equation}\label{eq:ExTrivAutocat}
            \begin{split}
                M &\coloneqq \{m_1, m_2\} \\[0.5em]
                I &: = \{m_1\} \\[0.5em]
                R &\coloneqq \{r_3, r_4\} \\[0.5em]
                R_I &\coloneqq \{r_1\} \\[0.5em]
                r_1&: \emptyset \rightarrow m_1 \\[0.5em]
                r_2&: m_1 \rightarrow \emptyset \\[0.5em]
                r_3&:  m_1 \rightarrow m_2 \\[0.5em]
                r_4&: m_1 + m_2 \rightarrow 2m_2 \\[0.5em]
                r_5&: m_2 \rightarrow \emptyset 
            \end{split}
        \end{equation}        
    \end{minipage}
    \begin{minipage}[c]{0.5\textwidth}
        \begin{tikzpicture}
            \node[draw, circle] (s) at (-2,-2) {$\emptyset$};
            \node[draw, circle] (d1) at (-2,2) {$\emptyset$};
            \node[draw, circle] (m1) at (0,0) {$m_1$};
            \node[draw, circle] (m2) at (2,0) {$m_2$};
            \node[draw, circle] (d2) at (2,2) {$\emptyset$};

            \node[draw, rectangle, font=\footnotesize\bfseries] (r1) at (-1,-1) {$r_1$};
            \node[draw, rectangle, font=\footnotesize\bfseries] (r2) at (-1,1) {$r_2$};
            \node[draw, rectangle, font=\footnotesize\bfseries] (r3) at (1,0) {$r_3$};
            \node[draw, rectangle, font=\footnotesize\bfseries] (r4) at (3.5,0) {$r_4$};
            \node[draw, rectangle, font=\footnotesize\bfseries] (r5) at (2,1) {$r_5$};

            \draw[->, red, line width=1pt] (s) to (r1);
            \draw[->, blue, line width=1pt] (r1) to (m1);
            \draw[->,red, line width=1pt] (m1) to (r2);
            \draw[->,blue, line width=1pt] (r2) to (d1);
            \draw[->,red, line width=1pt] (m1) to (r3);
            \draw[->,blue, line width=1pt] (r3) to (m2);
            \draw[->,red, line width=1pt] (m1) to [bend right = 60] (r4);
            \draw[->,red, line width=1pt] (m2) to [bend right = 15] (r4);
            \draw[->,blue, line width=1pt] (r4) to [bend right = 15] node[midway, above] {$2$} (m2);
            \draw[->,red, line width=1pt] (m2) to (r5);
            \draw[->,black, line width=1pt] (r5) to (d2);  
        \end{tikzpicture}                
    \end{minipage}
    \caption{Description (\textbf{left}) and bipartite graph representation (\textbf{right}) of a reaction network under flow with a single, trivial organization that contains an AC.}
    \label{fig:TrivCores}
\end{figure}
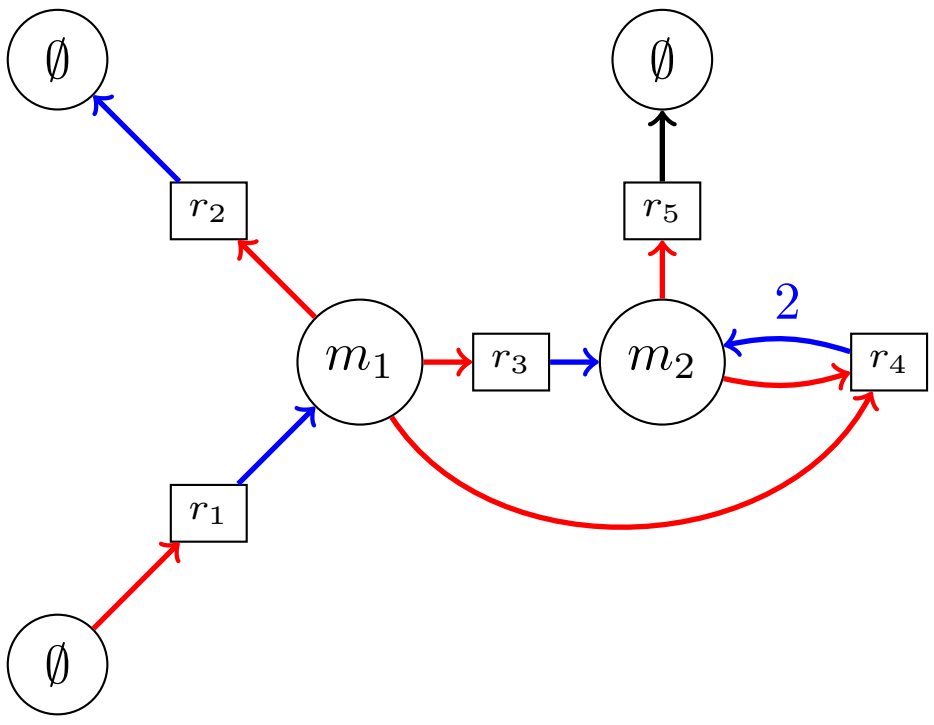

Lemma~\ref{lem:org_and_cores} yields a sufficient condition for finding ACs in organizations. However, that this condition is not a necessary one, is illustrated in the example of Fig.~\ref{fig:TrivCores}. Here, in fact, there is only one organization, a trivial one,  $O\coloneqq\{m_1, m_2\}$, which contains an AC, i.e., $(\{m_2\}, \{r_4\})$, nevertheless.

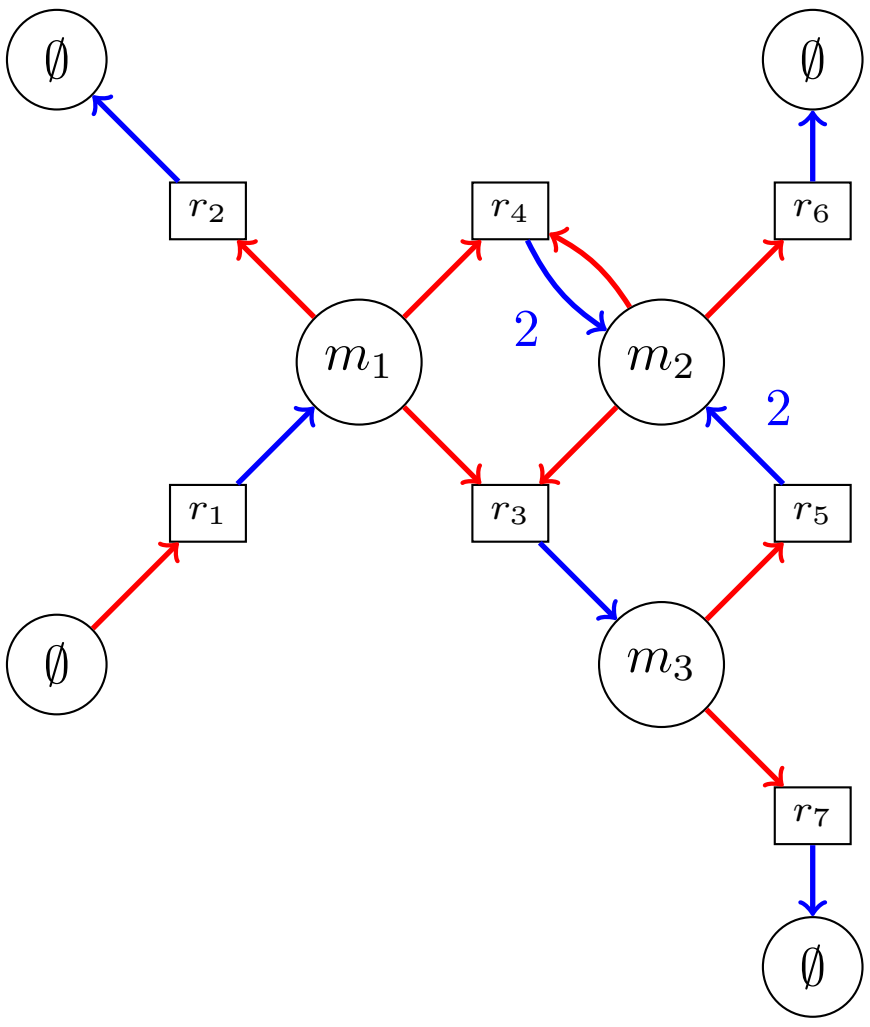
\begin{figure}[htb]
    \begin{minipage}[c]{0.5\textwidth}
        \begin{equation}\label{eq:ExNonTrivTwoCores}
            \begin{split}
                M &\coloneqq \{m_1, m_2, m_3\} \\[0.5em]
                I &: = \{m_1\} \\[0.5em]
                R &\coloneqq \{r_3, r_4, r_5\} \\[0.5em]
                R_I &\coloneqq \{r_1\} \\[0.5em]
                r_1&: \emptyset \rightarrow m_1 \\[0.5em]
                r_2&: m_1 \rightarrow \emptyset \\[0.5em]
                r_3&:  m_1 + m_2 \rightarrow 2m_2 \\[0.5em]
                r_4&: m_1 + m_2 \rightarrow m_3 \\[0.5em]
                r_5&: m_3 \rightarrow 2m_2 \\[0.5em]
                r_6&: m_2 \rightarrow \emptyset \\[0.5em]
                r_7&: m_3 \rightarrow \emptyset 
            \end{split}
        \end{equation}
    \end{minipage}
    \begin{minipage}[c]{0.5\textwidth}
        \begin{tikzpicture}
            \node[draw, circle] (s) at (-2,-2) {$\emptyset$};
            \node[draw, circle] (d1) at (-2,2) {$\emptyset$};
            \node[draw, circle] (m1) at (0,0) {$m_1$};
            \node[draw, circle] (m2) at (2,0) {$m_2$};
            \node[draw, circle] (m3) at (2,-2) {$m_3$};
            \node[draw, circle] (d2) at (3,2) {$\emptyset$};
            \node[draw, circle] (d3) at (3,-4) {$\emptyset$};

            \node[draw, rectangle, font=\footnotesize\bfseries] (r1) at (-1,-1) {$r_1$};
            \node[draw, rectangle, font=\footnotesize\bfseries] (r2) at (-1,1) {$r_2$};
            \node[draw, rectangle, font=\footnotesize\bfseries] (r3) at (1,-1) {$r_3$};
            \node[draw, rectangle, font=\footnotesize\bfseries] (r4) at (1,1) {$r_4$};
            \node[draw, rectangle, font=\footnotesize\bfseries] (r5) at (3,-1) {$r_5$};
            \node[draw, rectangle, font=\footnotesize\bfseries] (r6) at (3,1) {$r_6$};
            \node[draw, rectangle, font=\footnotesize\bfseries] (r7) at (3,-3) {$r_7$};
            
            \draw[->, red, line width=1pt] (s) to (r1);
            \draw[->, blue, line width=1pt] (r1) to (m1);
            \draw[->, red, line width=1pt] (m1) to (r2);
            \draw[->, blue, line width=1pt] (r2) to (d1);
            \draw[->, red, line width=1pt] (m1) to (r3);
            \draw[->, red, line width=1pt] (m2) to (r3);
            \draw[->, red, line width=1pt] (m1) to (r4);
            \draw[->, red, line width=1pt] (m2) to [bend right = 15] (r4);
            \draw[->, blue, line width=1pt] (r4) to [bend right = 15] node[midway, below left] {$2$} (m2);
            \draw[->, blue, line width=1pt] (r3) to (m3);
            \draw[->, red, line width=1pt] (m3) to (r5);
            \draw[->, blue, line width=1pt] (r5) to node[midway, above right] {$2$} (m2);
            \draw[->, red, line width=1pt] (m2) to (r6);
            \draw[->, blue, line width=1pt] (r6) to (d2);
            \draw[->, red, line width=1pt] (m3) to (r7);
            \draw[->, blue, line width=1pt] (r7) to (d3);
        \end{tikzpicture}                
    \end{minipage}
    \caption{Description (\textbf{left}) and bipartite graph representation (\textbf{right}) of a reaction network under flow with two ACs in one non-trivial organization.}
    \label{fig:NonTrivTwoCores}
\end{figure}

On the contrary, Lemma~\ref{lem:org_and_cores} does not restrict the number of ACs that can appear inside of a higher-order organization $(O_1)$. To see this, consider the example in Fig.~\ref{fig:NonTrivTwoCores}. In this instance, besides the trivial organization $\bar{I}=\{m_1\}$, there is only one non-trivial organization, i.e., the one containing all species $O\coloneqq \{m_1, m_2, m_3\}$. In this case, two ACs reside in $(O, R_O)$, i.e., $(\{m_2\}, \{r_3\})$ as well as $(\{m_2, m_3\}, \{r_4, r_5\})$.

Our findings are in line with the findings of Kreyssig et al. \cite{Kreyssig2012}, who showed that every organization under flow, except the smallest, contains a cycle absent from its sub-organizations. An analogous result, established here for ACs, suggests a close relationship between these cycles and ACs. However, since \cite[Lemma 1]{Kreyssig2012} requires only semi-self-maintenance, which does not necessarily entail net production of every species not supplied by an inflow reaction, the constructed cycles need not be autocatalytic themselves, even if self-maintenance is additionally imposed. To illustrate this, consider the example in Eq.~\refeq{eq:ExNonTrivTwoCores}, with $r_5$ replaced by $r'_5: m_3 \rightarrow m_2 + m_4$ and an additional outflow for $m_4$. The cycle $(m_2,m_3,m_2)$ is not autocatalytic, while $\{m_1,m_2,m_3,m_4\}$ still forms an organization. As autocatalytic cores were shown to exhibit a strongly connected bipartite graph representation \cite{Golnik2026a, Golnik2026b}, our findings build on and extend previous results on cycles in organizations \cite{Kreyssig2012}.

\subsection{Algorithm to compute the persistent subspace complexity} \label{sec:workflow}

\begin{figure}[h!]
\centering
\includegraphics[width = 0.87\textwidth]{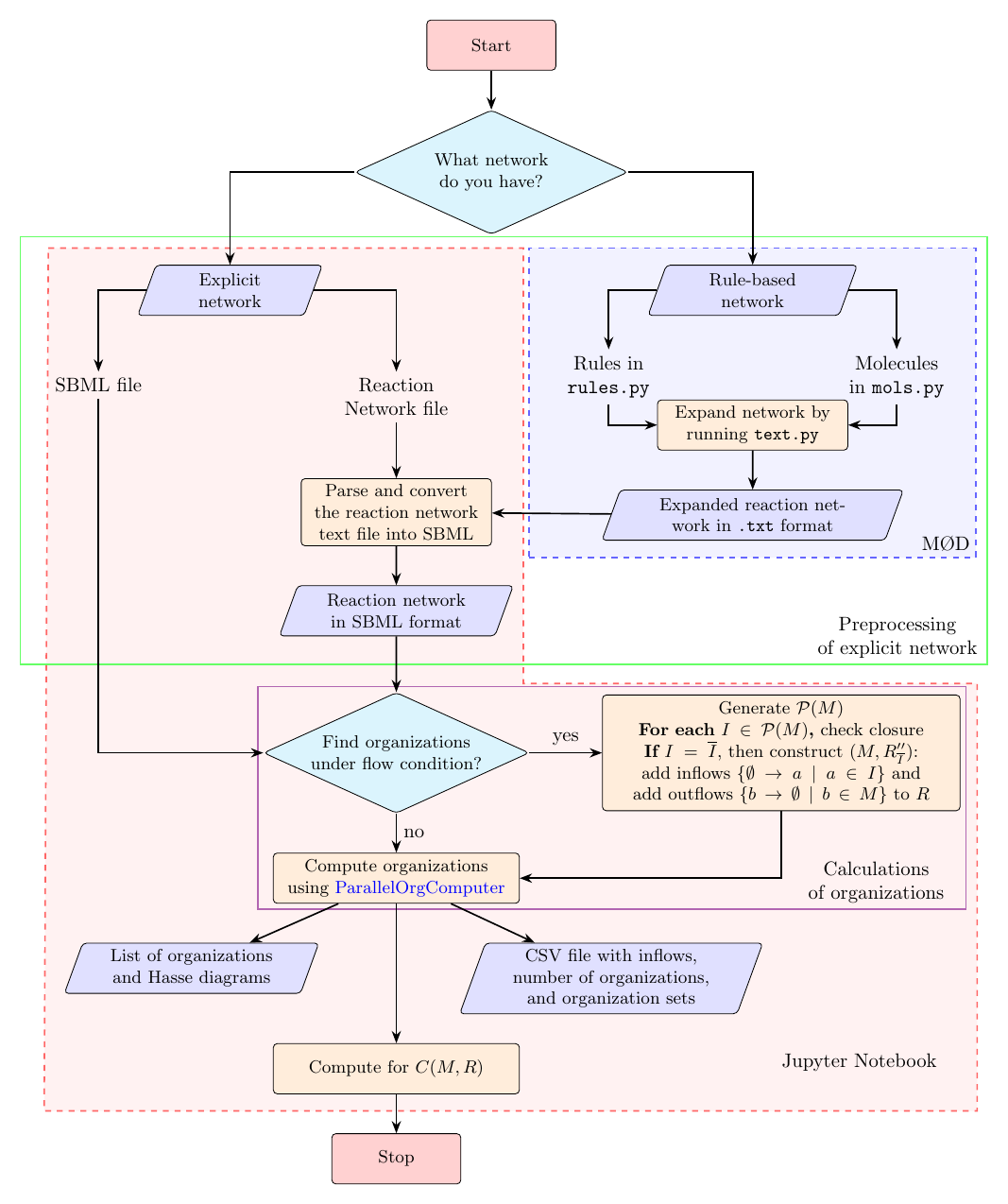}
    \caption{Workflow for computing the persistent subspace complexity of a reaction network. The upper part of the diagram shows the preprocessing stage (enclosed in a solid green box), where an explicit or rule-based network is converted into an explicit reaction-network representation. The lower part shows the organization analysis (enclosed in a solid violet box) under flow conditions, in which closed inflow subsets are enumerated, organizations are computed for each resulting configuration, and the results are summarized in a CSV file and Hasse diagrams, which are then used to compute the subspace complexity $C(M, R)$. The shaded regions indicate the software components used in each stage: the blue box corresponds to the M\O D preprocessing pipeline, and the red box corresponds to the Jupyter Notebook used for the organization computations.}
    \label{fig:workflow}
\end{figure}

Although the main focus of this work is on CRNs under flow conditions, the computational pipeline is applicable to both CRNs under flow and no-flow conditions (see also Def. 1 in Supplement). The evaluation of the persistent subspace complexity of a CRN proceeds through the workflow summarized in Fig.~\ref{fig:workflow} and the tool's pseudocode provided in Algorithm~\ref{alg:persistent-complexity}. We briefly describe here the main steps of our pipeline, but details for each step and methods used can be consulted in the Supplement and documentation of our tool in GitHub: \href{https://github.com/Dezamistas/Subspace_Complexity}{Dezamistas/Subspace\_Complexity}.

Starting from an input network $(M,R)$, the pipeline first distinguishes between an 'explicit' representation and a 'rule-based' representation. In the explicit case, the reaction network is parsed directly from a reaction network file or from a format file in Systems Biology Markup Language (SBML, https://sbml.org/). In the rule-based case, the network is first expanded by the pre-processing step of the software package M\O D \cite{Andersen2016, Andersen2019} (see Supplement), which uses the rules in \texttt{rules.py} and the molecular set in \texttt{mols.py} to generate an explicit reaction network in text format. This explicit network is then converted into SBML format, and then passed to the organization-computation stage. The second stage of the workflow, shown in the lower part of Fig.~\ref{fig:workflow}, performs the organization analysis under flow conditions. For each subset $I \in \mathcal{P}(M)$, the algorithm checks if $I$ is closed. Whenever $I = \overline{I}$, then inflow reactions $\emptyset \rightarrow a$ for all $a \in I$ and outflow reactions $b \rightarrow \emptyset$ for all $b \in M$ are added to the original reaction set $R$.

The resulting systems $(M,R_I'')$ are then processed by \texttt{ParallelOrgComputer} to determine the organizations and the corresponding Hasse diagrams (Lemma~\ref{lem:org_and_cores}). The output of this process is written to a \texttt{CSV} file, along with the corresponding inflow set and the number of organizations found. The final output is the calculation of the persistent subspace complexity of the given network, $C(M,R)$ (see Algorithm~\ref{alg:persistent-complexity}).

The computational time of our algorithm scales exponentially with $|M|$ and $|\overline{I}|$, driven by the enumeration of possible closed inflows, $|\mathcal{P}(M)| = 2^{|M|} = 2^n$ (Lemma~\ref{lem:min_max_org}). For each closed inflow configuration, the organization computation itself depends on the size and combinatorial structure of the network. Therefore, the total runtime is dominated by the repeated evaluation of the organization problem across all closed subsets. This makes the method exact, but it is computationally expensive for large networks with many independent reactions (see Example~\ref{model:self-replicators}). 

\begin{algorithm}[t]
  \caption{Computation of persistent subspace complexity}
  \label{alg:persistent-complexity}
  \begin{algorithmic}[0]
    \State \textbf{Input:} Reaction network $(M,R)$
    \State \textbf{Output:} Persistent subspace complexity $C(M,R)$
    \State C := 0
    \ForAll{$I \in \mathcal{P}(M)$ and $I$ is closed}
      \State \textbf{Construct} $(M,R_I'')$ with:
      \State \hspace{\algorithmicindent} $R_I'' = R \cup \{\emptyset \rightarrow a \mid a \in I\} \cup \{b \rightarrow \emptyset \mid b \in M\}$
      \State \textbf{Compute} all organizations $\mathcal{O}((M,R_I''))$
    \EndFor
    \State $C(M,R) \coloneqq \log_2(\max_I( |\mathcal{O}((M,R_I''))|))$
    \State \textbf{Return} $C(M,R)$
  \end{algorithmic}
\end{algorithm}

\subsection{Overview of applications}
\label{model:empty}

In what follows, we illustrate how our novel method works across different types of CRNs and how the corresponding persistent subspace complexities reflect the dynamics of the system under flow conditions. A summary of these results is shown in Table~\ref{tab:org_sum}. To demonstrate the lower and upper bounds stated in Lemma \ref{lem:min_max_org}, we present a simple reversible network (Section~\ref{model:reversible}) and a self-replicators network (Section~\ref{model:self-replicators}), which exhibits the expected minimum and maximum persistent subspace complexities, respectively. Finally, we apply our method to analyze two chemically more complex CRNs: a network of cross-catalysis designed to be mass-conservative (Section~\ref{model:mutual_catalysis}), and the abiotic synthesis of adenine from hydrogen cyanide (HCN) (Section~\ref{model:Oro}) as identified by Oró and coauthors in the 1960s \cite{Oro1960, Oro1961a, Oro1961b, Oro1962} under prebiotic conditions. We also used the \texttt{autogatito} program of Golnik et al. \cite{Golnik2026b, Golnik2026d} and the \texttt{autocatalytic\_cores\_lib} tool of Gagrani et al. \cite{Gagrani2024} to identify the ACs with and without explicit catalysis for these four networks (see Supplement).

\begin{table}[b]
  \centering
 \captionsetup{labelfont={small,bf}, textfont=footnotesize}
  \caption
    [table heading]
    {Summary of the structural properties of the networks analyzed and their persistent subspace complexity.}
    \begin{tabular}{
    p{3.5cm}
    >{\centering\arraybackslash}p{0.25cm}
    >{\centering\arraybackslash}p{0.25cm}
    >{\centering\arraybackslash}p{0.5cm}
    >{\centering\arraybackslash}p{0.4cm}
    >{\centering\arraybackslash}p{1.0cm}
    >{\centering\arraybackslash}p{0.8cm}
    >{\centering\arraybackslash}p{0.5cm}
    >{\centering\arraybackslash}p{0.8cm}
    }
    \toprule
Network type & $|M|$ & $|R|$ & $2^{|M|}$ & $|\overline{I}|$ & $|\overline{I}_{\max|O|}|$ & $\max|O|$ & $|AC|$ & $C(M,R)$\\
\midrule

Simple reversible & 7 & 18 & 128 & 1 & 1 & 1 & 3 & 0\\
Self-replicators & 4 & 3 & 16 & 16 & 1 & 8 & 3 & 3\\
Cross-linked catalysis & 5 & 7 & 32 & 10 & 2 & 4 & 3 & 2\\
Abiotic adenine synthesis & 11 & 9 & 2048 & 189 & 84 & 2 & 3 & 1\\
\bottomrule
\end{tabular}
    \caption*{Symbology: $|M|$, number of molecules; $|R|$, number of reactions; $2^{|M|}$, number of possible inflow combinations; $|\overline{I}|$, number of closed inflow sets; $|\overline{I}_{\max|O|}|$, number of closed inflow sets that yield the maximum number of organizations; $\max|O|$, maximum number of organizations; $|AC|$, number of autocatalytic cores; $C(M,R)$, persistent subspace complexity.}
    \label{tab:org_sum}
\end{table}

\subsection{Simple reversible network}
\label{model:reversible}

\begin{figure}[h!]
\centering
\begin{tabular}{cc}

\includegraphics[width = 0.5\linewidth]{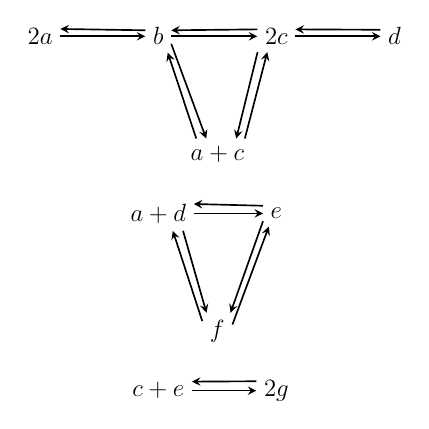}
&
\raisebox{45ex}{\parbox[t]{5.5cm}{%
\small
\[
\begin{aligned}
&\textbf{Linkage class 1:}\\
r_1 &: 2a\to b & r_2 &: b\to 2a\\
r_3 &: b\to 2c & r_4 &: 2c\to b\\
r_5 &: 2c \to d & r_6 &: d \to 2c\\
r_7 &: 2c\to a{+}c & r_8 &: a{+}c\to 2c\\
r_9 &: a{+}c\to b & r_{10} &: b\to a{+}c\\[4pt]
&\textbf{Linkage class 2:}\\
r_{11} &: a{+}d\to e & r_{12} &: e\to a{+}d\\
r_{13} &: e\to f & r_{14} &: f\to e\\
r_{15} &: f \to a{+}d & r_{16} &: a{+}d\to f\\[4pt]
&\textbf{Linkage class 3:}\\
r_{17} &: c{+}e\to 2g & r_{18} &: 2g\to c{+}e
\end{aligned}
\]
}}
\\
(a) & (b)
\\
\end{tabular}%

\caption{%
\textbf{(a)} A weakly reversible network taken from the lectures of Feinberg \cite{Feinberg1979} and its
\textbf{(b)} corresponding linkage classes. Given that any inflow generates the whole network, it has at most one organization; and thus, the subspace complexity of this network is zero bit.
}
\label{fig:weakly_reversible}
\end{figure}

We begin with a reversible reaction network taken from the lectures by Feinberg \cite[Eq.~(3.21)]{Feinberg1979}, a classical example in CRNT. The network is formed by seven molecular species and 18 reactions (Fig.~\ref{fig:weakly_reversible}a). The network is \textit{reversible} because for any reaction $a \rightarrow b$, the reverse reaction $b \rightarrow a$ is also part of the network \cite{Deng2011}.

The network has three linkage classes, consisting of 10, 6, and 2 reactions, respectively (Fig.~\ref{fig:weakly_reversible}b). Note further that this network is \textit{weakly reversible} because there is a directed reaction path from any complex to any other within the same linkage class \cite{August2010, Shinar2011, Hernandez2021}. Thus, in all linkage classes, any individual reaction is always part of a directed reaction cycle.

These properties hold as well whenever there is an inflow of species. For example, any inflow of molecules $a, b, c,$ or $d$ in linkage class 1 will produce the set of molecules $\{a, b, c, d\}$ (Fig.~\ref{fig:weakly_reversible}b). Consequently, all six reactions in linkage class 2 will also take place, starting with $r_{11}$, which in turn will add molecules $e$ and $f$ to the set of molecules produced directly. Once the molecule $e$ is formed, $r_{17}$ will occur, followed by $r_{18}$, completing the propagation through the linkage class 3. Similarly, an inflow of either species $e$ or $f$ can initiate the same cascade of reactions, ultimately leading to the generation of all other molecules in the network.

We can  see that the closure of all possible inflow sets of this network is its complete set of molecular species, $\{a, b, c, d, e, f, g\}$. Because the closure of the inflow is always self-maintaining, it is an organization as well. In fact, this is the only organization of this network, a trivial one (Def.~\ref{def:trivial-org}). Following Def.~\ref{def:complexity}, this implies that the persistent subspace complexity of this network is zero, $C(M, R) = 0$ bits.

The analysis of the autocatalytic structure of this network revealed the presence of three distinct ACs: \textit{Core 1:} $(\{c\}, \{r_8\})$, \textit{Core 2:} $(\{b, c\}, \{r_3, r_9\})$, \textit{Core 3:} $(\{a, b\}, \{r_2, r_9\})$. These ACs highlight localized feedback loops through which certain molecular subsets can sustain their own production. For example, \textit{Core 1} shows mutual reinforcement between species $a$ and $c$, while \textit{Core 2} and \textit{Core 3} show how species $b$ can serve as an intermediate that promotes the formation of $a$ or $c$. The nature of the overall system ensures that any inflow of one or more species activates all cores simultaneously, ultimately driving the formation of all molecules.

This finding indicates that multiple ACs can exist in simple reversible networks, as defined here. However, mutual activation of ACs within a network eliminates possibilities of forming intermediate or nested organizations. Hence, for networks in which any inflow species can trigger all reactions to occur, the only possible organization is the complete molecular set, $O = M$.

\subsection{Network of self-replicators}
\label{model:self-replicators}

In order to show networks with the highest subspace complexity, we take a network of self-replicators \cite{Eigen1977, Schuster2019} to be defined by

\[
M=\{s, a_1, a_2,\dots ,a_{n-1}\} \quad , \quad R =\{s+a_i \rightarrow 2a_i| i = 1, \dots n-1\}.
\]\\

In this example, we consider a network with $n=4$, $M=\{s, a_1, a_2, a_3\}$ and three reactions:
\begin{align*}
    R = \{r_1: \; & s + a_1 \rightarrow 2 a_1,\\
         r_2: \; & s + a_2 \rightarrow 2 a_2, \\
         r_3: \;& s + a_3 \rightarrow 2 a_3 \},
\end{align*}

where $s$ is the substrate that facilitates the autocatalytic replication of each replicator $a_i$, allowing it to produce an additional copy of itself. Although possible, no population selective process is designed here \cite{Schuster2019}, since these independently reproducing replicators $a_i$ ($i=1, 2, \dots, n$) are not coupled or competing through the exploitation of the common influx of substrate $s$ under flow conditions.

\begin{figure}[h!]
\centering
\begin{tabular}{cc}

\includegraphics[width = 0.45\linewidth]{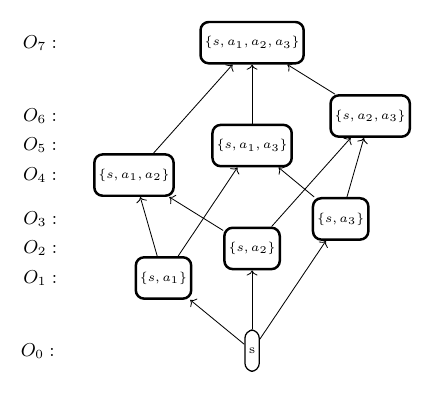}
&
\includegraphics[width = 0.52\linewidth]{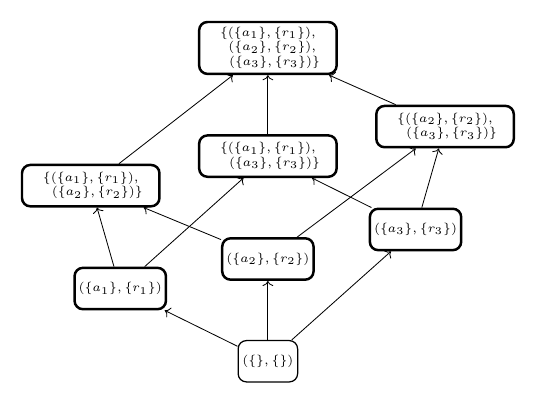}
\\
(a) & (b)
\\
\end{tabular}%
\caption{
The Hasse diagram of the \textbf{(a)} organizations and the corresponding \textbf{(b)} active ACs that can be formed in a network of self-replicators under flow conditions, given $\{s\}$ as an inflow molecule. Reactive organizations and cores are marked by nodes with a thicker border. There are only three independent ACs driving the network, one core for each first-order organization $O_1$, $O_2$, and $O_3$, which can be combined across the second-order organizations $O_4$, $O_5$, and $O_6$, and further combined to form the third-order organization $O_7$. 
}
\label{fig:self_rep_orgv2}
\end{figure}

While analyzing this network of self-replicators under flow $(M,R_I'')$ with our approach, we found that the closure of any inflow set is the inflow set itself. Because this network has one substrate $\{s\}$, the $\max|\mathcal{O}((M,R_I''))| = 2^{n-1} = 2^{4-1}= 2^3 = 8$ (Lemma~\ref{lem:min_max_org}), obtained from the inflow $I = \{s\}$ and the seeding of each self-replicator $a_i$ at least once. All organizations take the form $\{s\} \cup M'$, where $M' \subseteq M \setminus \{s\}$. Since the largest organization count for this network is eight, its corresponding persistent subspace complexity is $C(M,R) = \log_2(8) = 3$ bits, which is produced by the inflow set $\{s\}$ only (see Fig.~\ref{fig:self_rep_orgv2}a).

This result is expected since an inflow of the substrate $s$ enables any catalyst molecule $a_i$ to self-replicate, ensuring the self-maintenance of that molecule within the system. This finding is consistent with the results of the AC analysis, which identified exactly three ACs, corresponding to the three disjoint reactions in the network. With the exception of $O_0$, all seven non-trivial organizations ($O_1, \dots O_{7}$) contain at least one AC (see Fig.~\ref{fig:self_rep_orgv2}b). In a network of self-replicators, thus, each reaction in the network is itself autocatalytic because each reaction operates independently on a distinct species configuration.

Note that the persistent subspace complexity of $|M| - 1$ is the highest that can be achieved with mass-conserving reactions. If arbitrary reactions are allowed, a maximal persistent subspace complexity of $|M|$ can be obtained, as for the following network:

\[
M=\{ a_1, a_2,\dots ,a_{n}\} \quad , \quad R =\{a_i \rightarrow 2a_i| i = 1, \dots n\}.
\]\\

\subsection{Cross-linked catalytic network}
\label{model:mutual_catalysis}

We analyzed a cross-linked catalytic network consisting of five molecules $M=\{a, b, c, d, e\}$ and seven reactions, which involves mutual catalysis among some of its molecular species (Fig.~\ref{fig:cross_linked_autocatalytic_network}). This network was designed to be mass-conservative (see Supplement). 

\begin{figure}[h!]
\centering
\begin{tabular}{cc}

\includegraphics[width = 0.5\linewidth]{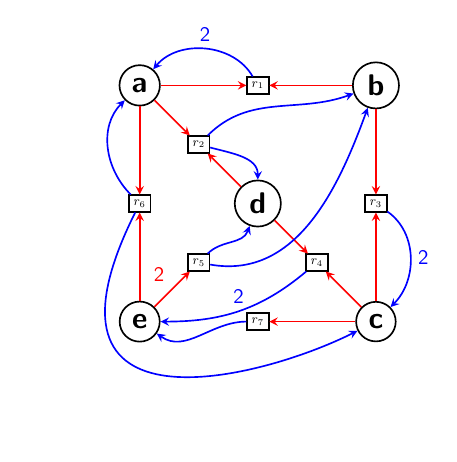}
&
\raisebox{37ex}{\parbox[t]{6.0cm}{%
\small
\begin{align*}
    R = \{r_1: \; & a + b \rightarrow 2a,\\
         r_2: \; & a + d \rightarrow d + b, \\
         r_3: \; & b + c \rightarrow 2c, \\   
         r_4: \; & c + d \rightarrow 2e, \\
         r_5: \; & 2e \rightarrow b + d, \\
         r_6: \; & a + e \rightarrow a + c, \\
         r_7: \; & c \rightarrow e \}
\end{align*}
}}
\\
(a) & (b)
\\
\end{tabular}%

\caption{%
\textbf{(a)} An abstract example depicting a cross-linked catalytic network, with its \textbf{(b)} corresponding set of reactions. Circular nodes represent molecules ($a, b, ..., e$) and rectangular nodes represent reactions ($r_1, r_2, ..., r_k$). The red arrows represent reactants while the blue arrows represent products. Molecules that are consumed and produced more than once are labeled with the respective stoichiometry next to the corresponding arrows.\\}
\label{fig:cross_linked_autocatalytic_network}
\end{figure}

\begin{figure}[h!]
\centering
\begin{tabular}{cc}

\includegraphics[width = 0.4\linewidth]{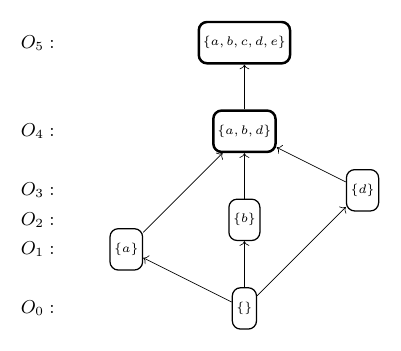}
&
\includegraphics[width = 0.57\linewidth]{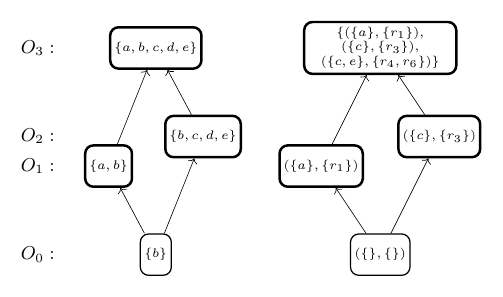}
\\
(a) & (b)
\\
\end{tabular}%

\caption{%
These Hasse diagrams represent the corresponding hierarchical structure of organizations of the cross-linked catalytic network under \textbf{(a)} non-flow and \textbf{(b)} flow conditions (with molecule \{b\} as an inflow), along with the active ACs in every organization. Organizations are hierarchically depicted with their corresponding $k$-th order level. Reactive organizations and cores are marked by nodes with a thicker border. 
}
\label{fig:mutualcat_hasse}
\end{figure}

When this cross-linked catalytic network is analyzed with our approach with no inflows or outflows, we observe that it has six organizations (Fig.~\ref{fig:mutualcat_hasse}a). Under non-flow conditions, we have shown that an empty set is the minimum organization, $(O_{0}= \emptyset)$. All first-order organizations directly above the empty set are non-reactive ones, since they are individual molecules: $O_2= \{a\}, O_3= \{b\}, O_4= \{d\}$ (Def.~\ref{def:reactive-org}). The interaction between these molecules is only observed in the non-trivial and second-order organization, $O_5= \{a, b, d\}$, which is autocatalytic with $Core \;1: (\{a\}, \{r_1\})$. Given that there is no inflow of molecules, the maximum organization, which is the complete set of molecules $(O_5= \{a, b, c, d, e\})$, will only form when the molecule $\{c\}$ is seeded (once) at some point in the system (Fig.~\ref{fig:mutualcat_hasse}a).

We then tested all closed subsets ($|\overline{I}|=10$) of the molecules $\{a, b, c, d, e\}$ of the cross-linked catalytic network as inflow sets with our approach. The complete closure sets of every inflow set of molecules, along with their respective organization sets and active ACs, are shown in Table~1 in the Supplement. In the following, we only describe three inflow set cases. In Fig.~\ref{fig:mutualcat_hasse}b, we also show the Hasse diagram with the organizations and the corresponding active ACs generated with the inflow set $I = \{b\}$.

Under flow conditions, we found that only the inflow sets $I = \{b\}$ and $I = \{b,d\}$ can generate the maximum number of four organizations in the cross-linked catalytic network, reaching a persistent subspace complexity of $C(M,R) = \log_2(4) = 2$ bits. Since both inflow sets $\{b\}$ and $\{b,d\}$ are closed, it follows that $\mathcal{O}((M,R_{\{b\}}'')) \neq \mathcal{O}((M,R_{\{b,d\}}''))$. Consequently, the trivial and first-order organizations generated by both inflow sets are different. The organizations of $(M, R_{\{b\}}'')$ are $O_0 = \{b\}$ and $O_1 = \{a,b\}$, while those of $(M, R_{\{b,d\}}'')$ are $O_0 = \{b,d\}$ and $O_1 = \{a,b,d\}$. The AC analysis reveals that the reaction $r_1 \in R_1$ of \textit{Core 1}, located within the first-order organizations of both inflow sets, acts as a self-replicating mechanism that allows $O_1$ to persist once the molecule $a$ is seeded into the system. Notably, both inflow sets $I = \{b\}$ and $I = \{b,d\}$ can also generate the same higher-order organizational structures $O_2$ and $O_3$ (Fig.~\ref{fig:mutualcat_hasse}b). $O_2 = \{b,c,d,e\}$ is driven by the autocatalytic reaction $r_3 \in R_2$ of \textit{Core 2}, while $O_3 = \{a,b,c,d,e\}$ is maintained by the ACs \textit{Core 1, Core 2} and $\{r_4, r_6\} \in R_3$ of \textit{Core 3}. Each AC serves as the engine that sustains molecular interactions within non-trivial organizations in the cross-linked catalytic network, thereby exhibiting the property described in Lemma~\ref{lem:org_and_cores}.


It is important to emphasize that when using the other molecules $\{a,c,d,e\}$ individually as inflow sets, they can only produce a maximum of two or three organizations on their own (Table~1 in the Supplement). For example, when ${c}$ is supplied as an inflow, the closure of $\{c\}$ is the set $\{b, c, d, e\}$ and it can only produce two organizations in the network $(M, R_{\{c\}}'')$, $(O_1 = \{b, c, d, e\}, O_2 = \{a, b, c, d, e\})$. Note that the minimum organization is reactive and trivial as it is exactly the closure of $\{c\}$, which is implied by Lemma \ref{lem:complexity_closed}. Yet, these two organizations of $(M, R_{\{c\}}'')$ are also produced by the inflow sets generated by the combination of molecules with the same closure as $\{c\}$, which are the sets $\{b, c\}, \{c, e\}, \{c, d\}, \{b, c, e\}, \{b, c, d\}, \{c, d, e\}, \text{ and } \{b, c, d, e\}$, with the latest as the only closed set among them.

Consequently, only $\mathcal{O}((M,R_{\{b\}}''))$ and $\mathcal{O}((M,R_{\{b,d\}}''))$ can produce the maximum persistent subspace complexity of the cross-linked catalytic network. However, we consider that the persistent subspaces of $\mathcal{O}((M,R_{\{b\}}''))$ are more feasible in the event that the supply of inflow molecules is constrained in a mass-conservative network with mutual catalysis, as defined here. In this case, $b$ represents a key inflow molecule, as on its own can generate the same organizations for both inflow sets $\{b\}$ and $\{b,d\}$ through the same ACs -- one of which does not include $\{b\}$ (\textit{Core \;3})-- and through the seeding of molecules $\{a\}$ and $\{c\}$ only once (Fig.~\ref{fig:mutualcat_hasse}b).

\subsection{Prebiotic adenine synthesis}
\label{model:Oro}

\begin{figure}
    \centering
    \includegraphics[width = \linewidth]{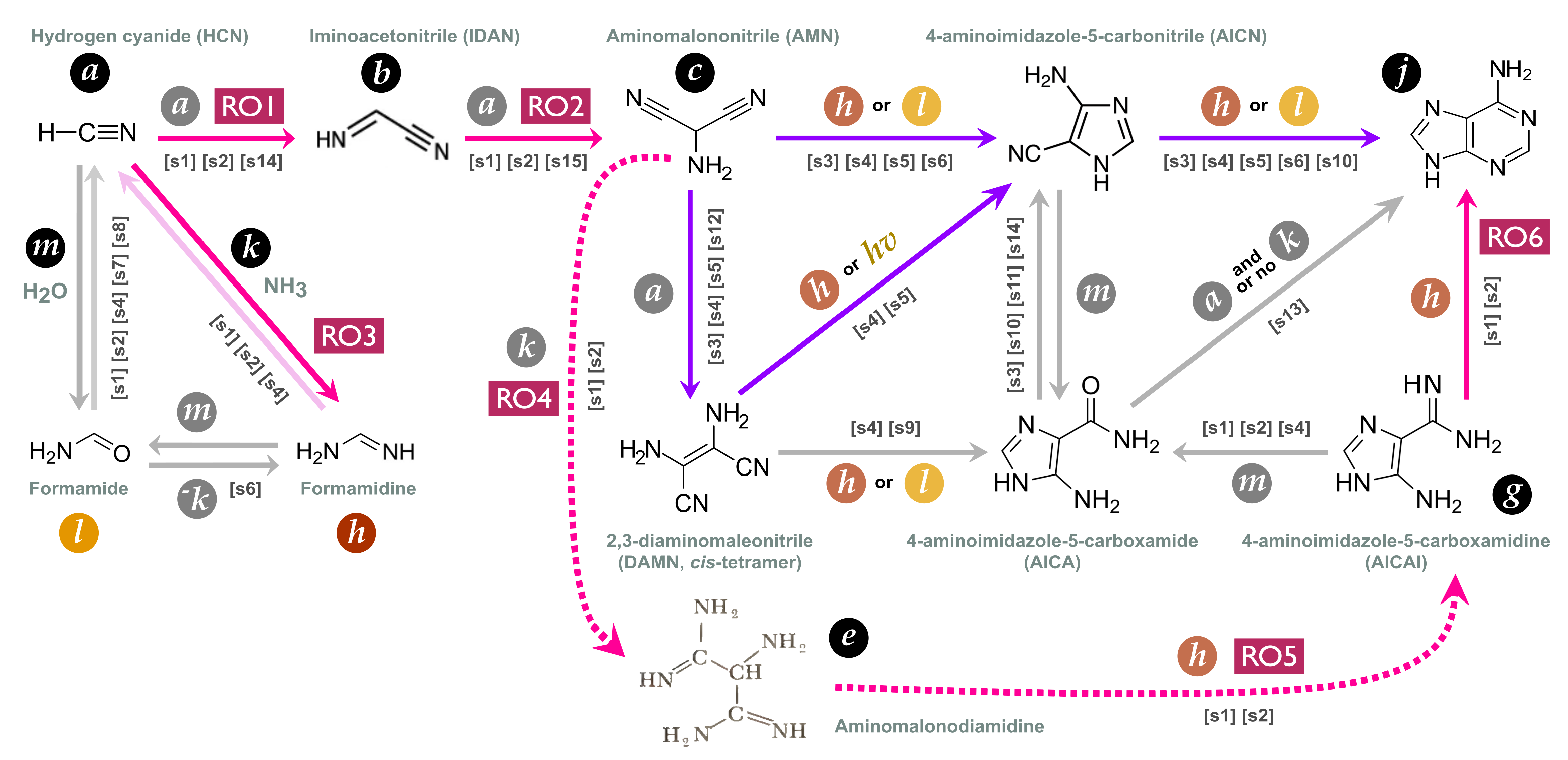}
    \caption{Experimentally prebiotic schemes of adenine's synthesis, highlighting the six reactions of Or\'{o}'s model \cite{Oro1961b, Oro1962, Sanchez1967} in pink arrows and boxes. \textbf{RO1}: condenses HCN under basic conditions to iminoacetonitrile ($b$: IDAN); \textbf{RO2}: aminomalononitrile ($c$: AMN) is formed \emph{via} addition of HCN to IDAN; \textbf{RO3} and \textbf{RO4}: ammonolysis of HCN and AMN to the corresponding amidines, formamidine ($h$) and aminomalondiamidine ($e$); \textbf{RO5}: condensation of aminomalondiamidine with formamidine to yield cyclic 4-amino-5-substituted imidazoles, such as 4-aminoimidazole-5-carboxamidine ($g$: AICAI) or 4-aminoimidazole-5-carboxamide (AICA) or 4-amino-1H-imidazole-5-carbonitrile (AICN); \textbf{RO6}: adenine is formed \emph{via} condensation of (preferably) AICAI with formamidine. Purple and gray arrows depict alternative (AMN, DAMN, AICA) pathways. Molecules are letter coded according to Fig.~\ref{fig:Oro}, including formamide ($l$), H$_{2}$O ($m$) and light (\emph{hv}). Each reaction is experimentally supported by the corresponding reference numbers shown in brackets, as they are provided in Supplement.}
    \label{fig:adenine}
\end{figure}

We also analyzed the HCN network model reported by Joan Or\'{o} and colleagues in the 1960s \cite{Oro1960, Oro1961a, Oro1962, Ferris1966a, Sanchez1967, Ferris1968} for the abiotic synthesis of adenine under prebiotic conditions. Adenine is a common target of prebiotic studies because it is one of the four nucleotide bases that form the nucleic acids DNA and RNA. In the Or\'{o}'s mechanism \cite{Oro1961b,Oro1962}, adenine ($j$) is a condensate of five molecules of HCN ($a$) that are catalyzed by four molecules of ammonia ($k$: NH$_{3}$) through six reactions shown in Fig.~\ref{fig:adenine}, along with other convergent prebiotic schemes of adenine’s syntheses with experimental support. We derived the Or\'{o}'s mechanism from a rule-based model, which encodes all 11 molecules into 9 reactions by five rewrite rules only, using the software package M\O D \cite{Andersen2016, Andersen2019} (Fig.~\ref{fig:Oro} and Section~5 in Supplement).

Without inflow and outflow, the network has 100 non-reactive organizations. Thus, no reaction is enabled in any of such organizations, \emph{i.e.}, for all $O \in \mathcal{O}((M, R)), R_O=\emptyset$. These organizations can be obtained by combining the nine non-reactive organizations $O_1 = \emptyset, O_2 =  \{b\}, O_3 =  \{c\}, O_4 =  \{d\}, O_5 =  \{e\}, O_6 =  \{h\}, O_7 =  \{g\}, O_8 =  \{j\}, O_9 =  \{k\}$, such that no reaction is enabled. Under flow conditions but without any inflow molecule, the network $(M, R''_{\emptyset})$ has only the trivial empty organization. Thus, as expected, no molecule can persist under flow without an inflow.

To show the importance of the closure property in a larger network and to obtain its $C(M,R)$, we computed the organizations of the network under flow for every possible inflow set formed by the 11 molecules ($|M|=11$, $2^{|M|}=2048$ possible inflow sets). There are only 84 inflow sets that give us two organizations, which do not contain $k$ (NH$_{3}$) as an inflow molecule because its high reactivity in activating ACs generates one single trivial organization (Fig.~\ref{fig:Oro}). Rather than an inflow, $k$ was seeded (once) as a "catalyst" for the reactions of the network to take place with each fixed inflow set. Each of the 84 inflow sets requires at least two molecular species to generate a maximum of two reactive organizations through three ACs (\textit{Cores 1,2,3}), which are summarized in Figs.~\ref{fig:adenine_hasse}, \ref{fig:Oro}, and Table~3 in Supplement. Each inflow set generates one trivial organization ($O_0$), corresponding to the closure of the inflow set, and also one non-trivial organization ($O_1$) that contains adenine ($j$) and NH$_{3}$ ($k$), among other species products. Thus, the persistent subspace complexity of this network is $C(M,R) = \log_2(2) = 1$ bit, implying that there is only one non-trivial organization above the closure of particular inflows.

Our approach also identified HCN ($a$) and formamidine ($h$) as key molecular species dividing the 84 inflow sets into three categories: \textit{(i)} 56 inflow sets contain $a$ but not $h$ (e.g., $I=\{a, d\}$), \textit{(ii)} 12 inflow sets contain $h$ but not $a$ (e.g., $I=\{d, h\}$), and \textit{(iii)} 16 inflow sets contain both $a$ and $h$ molecules (e.g., $I=\{a, h\}$). The inflow sets that depend on HCN ($a$) are divided into $18$ equivalence classes with respect to their induced set of organizations, each of which follows the form: $I \cup \emptyset, I \cup \{b\}, I \cup \{c\},$ and $I \cup \{b,c\}$ (Table~3 in Supplement). The trivial organizations produced are always equal to the set of inflow molecules (\{$d, e$\}, \{$h, g$\}, or \{$h, j$\}) plus the closure of $a$ (\{$b, c$\}), $(\{I \cup \overline{\{a\}}\}) = \{I \cup \{a,b,c\}\}$, while the first-order organizations contain the set of all 11 molecules, $O_1=\{a, b, c, d, e, f, g, h, i, j, k\}$. These equivalence classes produce a similar organization set, since only the sets $\{I \cup \{a,b,c\}\}$ are closed. Following Lemma \ref{lem:complexity_closed}, this shows that we can just check the closed organizations, which are obtained by analyzing only the closed inflows of this network ($|\overline{I}|=189$ instead of $2^{|M|}=2048$). This approach reduces the computation of both organizations and $C(M,R)$ by $90.77\%$.

\begin{figure}
    \centering
    \includegraphics[width = 0.9\linewidth]{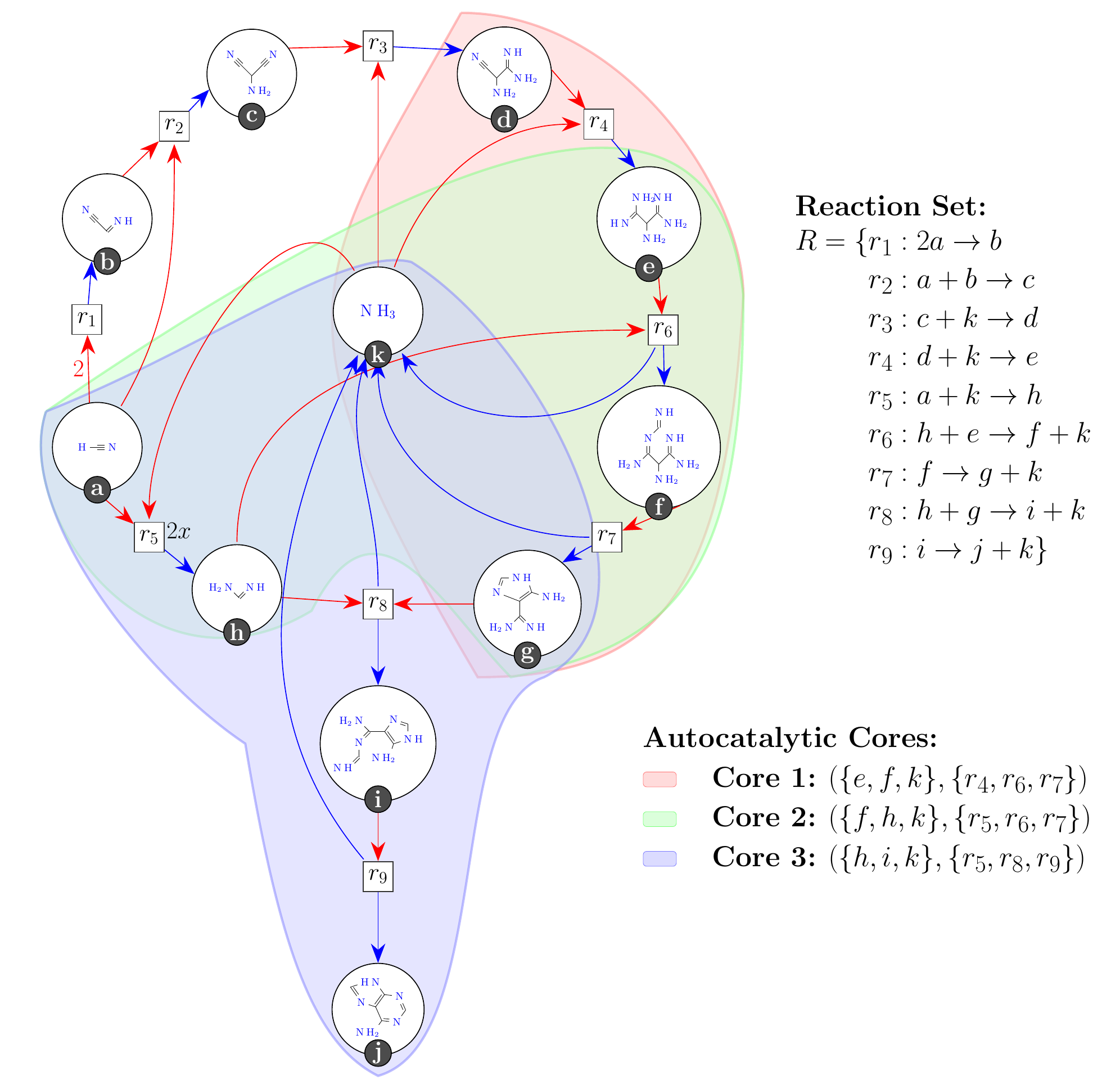}
    \caption{Network of Or\'{o}'s model for the prebiotic synthesis of adenine ($j$) from HCN ($a$) and NH$_{3}$ ($k$), see Fig.~\ref{fig:adenine}. The figure depicts nine reactions recreated for this network in a closed system, with the reaction set shown on the right (see details in Supplement). Molecules are represented by circular nodes and reactions are enclosed in square boxes, with a number outside the box when the reaction occurred more than once. Red arrows represent the reactants, while blue arrows represent the products. A colored number aside an arrow represents the stoichiometry. This figure is an adapted version of the original image published in MOD documentation by C. Flamm~\cite{Flamm2025}. The molecules participating in autocatalytic \textit{Core 1}, \textit{Core 2}, and \textit{Core 3} are highlighted in red, green, and purple, respectively.}
    \label{fig:Oro}
\end{figure}

For example, the trivial organization formed by the flow system $(M, R_{\{a,h\}}'')$ is $O_0= \{a, b, c, h\}$ because only $r_1$ and $r_2$ can occur, leading to the initial polymerization of HCN ($a$) into its dimer ($b$: IDAN) and trimer ($c$: AMN), respectively (Figs.~\ref{fig:adenine} and \ref{fig:adenine_hasse}). Here, $a$, along with its closure ($b$ and $c$), and $h$ on its own, form closed sets. The higher-order organization $O_1$ can only be reached when NH$_3$ ($k$) is seeded once in the system, allowing all remaining reactions $(r_3, r_4, r_5, r_6, r_7, r_8, r_9)$ and activation of the three ACs (\textit{Cores 1,2,3}) to take place (Fig.~\ref{fig:Oro}). The closure of $(M, R_{\{a,h\}}'')$ now becomes the entire set of molecules $\{a, b, c, d, e, f, g, h, i, j, k\}$. Both $O_0$ and $O_1$ are self-maintaining because every molecule consumed can be produced in equal amounts by the corresponding reactions and the inflow of $a$ and $h$ (Fig.~\ref{fig:adenine_hasse}). The persistent subspace formed by $O_1$ is consistent with the prevalence of AMN and DAMN pathways reported in experiments and computational predictions \cite{Roy2007, Stairs2017, Wolos2020, Perez2023} (see pathways colored pink and purple in Fig.~\ref{fig:adenine}).

In contrast, the 12 inflow sets that depend solely on formamidine ($h$) produce 12 unique two-set organizations through one single AC (\textit{Core 1}$: (\{e, f, k\}, \{r_4, r_6, r_7\})$, which cannot be produced by any other inflow set or ACs (see Table~3 in Supplement). All trivial (zero-order) organizations generated are equal to the set of inflows ($I = \overline{I} = O_0;$ Lemma~\ref{lem:complexity_closed}). Only after NH$_3$ ($k$) is seeded, the first-order organizations $O_1$ can be reached with 8 to 10 species, including the HCN's oligomers IDAN ($b$) and AMN ($c$), 2-amino-2-cyanoethanimidamide ($d$), adenine ($j$), and formamidine ($h$), but not including HCN ($a$): $O_1=\{(\{h\} \cup \{b, c, d, j\}) \cap \{d, e, f, g, h, i, j, k\}\}, 8 \leq |O_1| \leq 10 = |M \setminus \{a\}|$ (Fig.~\ref{fig:adenine_hasse}).

Notably, the flow network $(M, R_{\{d,h\}}'')$ corresponds to reactions RO5 and RO6 (see Fig.~\ref{fig:adenine}) reported and corroborated experimentally by Or\'{o} and colleagues \cite{Oro1961b, Oro1962, Sanchez1967}, which only requires a continuous flux of $d$ and $h$ in the system (Figs.~\ref{fig:adenine_hasse}). The abiotic synthesis of adenine from formamidine, without the presence of HCN, is feasible due to the high reactivity of its $>$C=NH groups \cite{Perez2023}, as vastly reported in the formamide network \cite{Hudson2012, Wang2013, Wolos2020, Enchev2021}. In ammonia-rich environments, experiments also show that formamidine facilitates independent conversions of AMN and DAMN to a pentamer of HCN, which can cyclize to give AICAI or AICA or AICN, and then any of these cyclic 4-amino-5-substituted imidazoles can produce adenine by reacting again with formamidine (and/or NH$_{3}$ and/or HCN mixtures) (see Fig.~\ref{fig:adenine}) \cite{Oro1961b, Oro1962, Ferris1966b, Sanchez1967, Shuman1979, Ferris1984, Roy2007, Stairs2017, Michaelian2021, Perez2023, Cappelletti2026}.

Furthermore, our autocatalysis analyzes confirm the crucial catalytic role of NH$_{3}$ ($k$) by allowing the system to reach its maximum molecular complexity. Once $k$ is seeded in the flow system, three interconnected ACs (\textit{Cores 1, 2, 3}) are formed by six tightly coupled reactions that also involve the activity and production of $k$ (Fig.~\ref{fig:Oro}). Notably, reactions $r_5, r_6, r_7 $ overlap in \textit{Cores 1, 2, 3}, which are essential for integrating multiple catalytic feedback loops that immediately lead to the fully connected organization of higher-order $O_1$ (Fig.~\ref{fig:adenine_hasse}). Conversely, removing the molecule $k$ or suppressing its generating reactions effectively breaks these feedback loops, provoking the network to exhibit multiple trivial organizations. These results agree well with studies showing that \(NH_{3}\) (or \(NH_{4}^{+}\)) is not just a pH regulator, but an active participant in the network that dictates the kinetics and specific reaction pathways to synthesize adenine \emph{via} formamidine from either HCN \cite{Perez2023} or formamide/formimidic acid \cite{Roy2007}.

Because formamide and formamidine are the hydration and amination products of HCN, respectively (see Fig.~\ref{fig:adenine}), cumulative evidence suggests that the abiotic synthesis of purines and pyrimidines in which HCN, formamide, formamidine, and ammonia participate might be highly interconnected \cite{Hudson2012, Kim2017, Stairs2017, Becker2019, Wolos2020, Enchev2021, Perez2023, Cappelletti2026}. Yet, we only investigated here a small subset of the HCN network, which is highly complex and is the subject of active research \cite{Wolos2020, Perez2023, Sandstrom2023}. Besides, alternative abiotic pathways to adenine have been reported with other precursors or intermediates \cite{Voet1983, Hudson2012, Wang2013, Enchev2021}, so that other persistent subspaces might be achieved through different inflow species than those analyzed here.

\begin{figure}[h!]
\centering
\includegraphics[width = \linewidth]{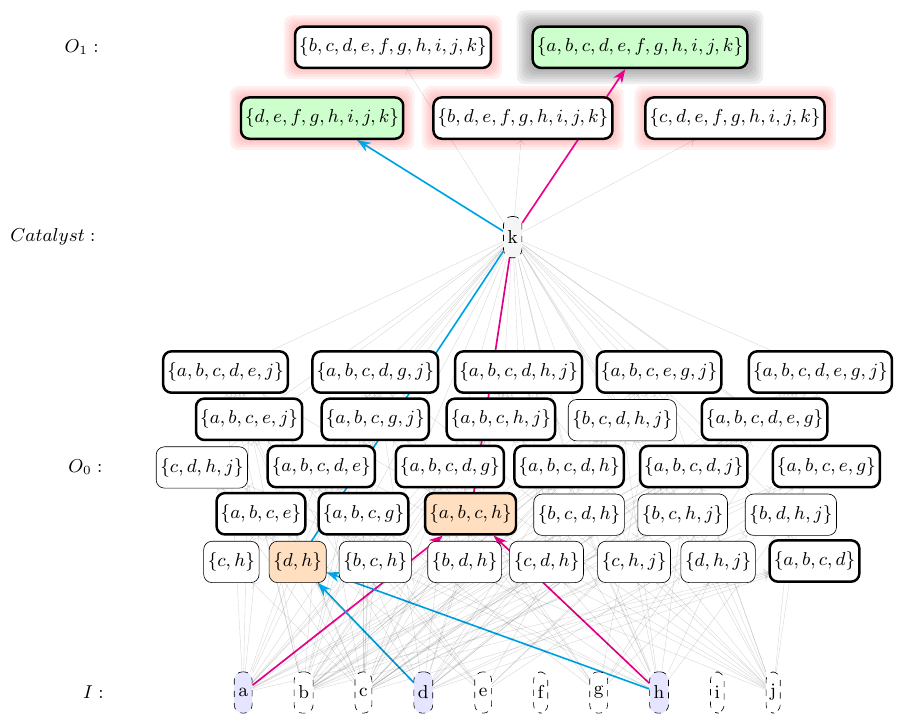}
\caption{Convoluted Hasse diagram for the prebitoic adenine synthesis network, showing two possible growth paths of organizations: pink path with $a$ (HCN) and $h$ (formamidine), and blue path with $d$ (2-amino-2-cyanoethanimidamide) and $h$ (formamidine). The two selected inflow sets (blue boxes), $a$ and $h$, and $d$ and $h$, induce the trivial organizations $O_0 = \{a, b, c, h\}$ and $O_0 = \{d, h\}$ (orange boxes), which grow upon addition of molecule $k$ (NH$_{3}$, gray box) into a higher-level organization $O_1 = \{a, b, c, d, e, f, g, h, i, j, k\}$ and $O_1 = \{d, e, f, g, h, i, j, k\}$ (green boxes), respectively. Solid rectangles denote organizations and dashed rectangles denote individual chemical species as inflow or catalyst, while rectangles with thicker borders indicate reactive organizations and with thin borders indicate non-reactive ones. Only the $O_1$ with a complete set of molecules contains the three active ACs (highlighted in gray), while the other four $O_1$ organizations contain only the \textit{Core 1} (highlighted in red); all organizations listed under $O_0$ are not autocatalytic. The full list of inflow combinations, corresponding $O_0$ and $O_1$ organizations, and their respective ACs is provided in the Supplement.}
\label{fig:adenine_hasse}
\end{figure}


\section{Discussion}
\label{discussion}

Finding a well-defined notion to assess the complexity of a network has been rendered infeasible \cite{Morzy2017}. This work has introduced \textit{persistent subspace complexity} $C(M,R)$ as a measure characterizing a CRN by the maximum number of organizations over all possible inflow species it can form under flow conditions. Because the set of species present in a steady state must form an organization \cite{Dittrich2007, Peter2023, Ibrahim2023}, the number of organizations for a given inflow is an upper bound on the number of qualitatively distinct persistent states. Whether each organization is actually reached depends on the kinetics and initial conditions, which are not considered here. Requiring an outflow of all species means that only species that are actively produced can persist (Def.~\ref{def:reactive-org}). This excludes the many inert organizations that inflate the organization count of closed systems, such as the 100 non-reactive organizations of the adenine synthesis network under non-flow conditions (Section~\ref{model:Oro}). Therefore, the non-flow variant of $C(M,R)$ (i.e., $C(M,R)_{\nonflow}$, Def. 1 in Supplement) is of limited use as a complexity measure, unless it is combined with a criterion that separates reactive from inert subspaces.

We show that the persistent subspace complexity of the networks analyzed here is primarily determined by their number of persistent organizations ($\max|O|$) rather than by their structural size (Table~\ref{tab:org_sum}). The weakly reversible network ($|M|=7$, $|R|=18$) has complexity $C(M,R)=0$ bits (Section~\ref{model:reversible}). The reason is structural: every non-empty inflow generates the complete species set, which is therefore the only possible organization. Whether this holds for other (weakly) reversible networks remains open. At the other extreme, the four-species network of non-competitive self-replicators reaches $C(M,R)=3$ bits (Section~\ref{model:self-replicators}), this is the bound $2^{|M|-1}$ for networks with a single shared substrate (Lemma~\ref{lem:min_max_org}). Here, the inflow of the substrate $s$ allows each replicator to be maintained independently, so that every combination of the three ACs forms an organization. The cross-linked catalysis network lies in between ($C(M,R)=2$ bits, $|M|=5$ species; Section~\ref{model:mutual_catalysis}), given that its reactions and ACs are coupled by mutual catalysis. For example, \textit{Core 3} requires species $a$ and $d$, which are maintained by other reactions of the network. As a result, only some combinations of ACs can produce autocatalytic self-maintaining organizations.

The adenine network is the largest network considered here ($|M|=11$, $2^{|M|}=2048$ possible inflow sets) and has $C(M,R)=1$ bit (Section~\ref{model:Oro}). That is, there are inflows that do not determine a unique set of persistent species for this network under flow, a property that is difficult to see at first glance. A maximum of two organizations are formed from the 84 different inflow sets containing HCN ($a$) and/or formamidine ($h$) through three ACs, from which the higher-order organizations always contain adenine ($j$) and NH$_3$ ($k$), both as species products. NH$_3$ was seeded as a catalyst rather than as an inflow molecule because its high reactivity leads to one single organization and to $\log_2(1) = 0$ bits. Once NH$_3$ is added, at least one of the three ACs gets activated, depending on the inflow species. For instance, all three ACs can be activated with an inflow of $a$ and $h$, while only \textit{Core 1} can be activated by inflows of $d$ (2-amino-2-cyanoethanimidamide) and $h$ in the higher-order organizations.

Several of our results are consistent with the reported experiments (see Fig.~\ref{fig:adenine}). The inflow $\{d,h\}$ corresponds to Reactions~5 and~6 (aminomalondiamidine $\rightarrow$ AICAI $\rightarrow$ adenine; Fig.~\ref{fig:adenine}) of Or\'{o} and colleagues \cite{Oro1961b, Oro1962, Sanchez1967}. The central roles of formamidine and ammonia found here agree with experimental and computational studies \cite{Perez2023, Wolos2020}. The autocatalytic behavior of HCN chemistry has also been observed before \cite{Fernandez2018, Andersen2013b, Perez2023, Novichkov2025}. To our knowledge, however, this is the first computational study that robustly identifies (stoichiometric) autocatalysis in the prebiotic Or\'{o}'s model of adenine synthesis from HCN. Nonetheless, these results should be interpreted within the limitations of the model. It comprises nine idealized reactions from a small subset of the HCN network \cite{Wolos2020, Perez2023}, no side reactions, kinetic or thermodynamic information are considered. Therefore, the agreement with known pathways is qualitative, and alternative routes, for example via formamide \cite{Hudson2012, Enchev2021}, may give rise to additional persistent subspaces.

At first glance, the persistent subspace complexity $C(M, R)$ of a network and the number of ACs ($\cores$) that are able to sustain its organizations seem to be independent (see Table~\ref{tab:org_sum}). This is unexpected, since autocatalysis and organizations are “productive” subnetworks, in the sense of admitting a flow that replenishes the subnetwork and adhere to additional properties such as well-formedness and closure, respectively (Section~\ref{subsec:autocatalysis}). Nevertheless, we have shown here that each non-trivial organization in networks under flow contain at least one AC (Cor.~\ref{cor:NonTrivCore}). Additionally, higher-order organizations differ from each of their direct lower-order organizations by gaining at least one new AC (Cor.~\ref{cor:SubOrgCores}). Yet, reactive trivial organizations may also contain ACs (Fig.~\ref{fig:TrivCores}), 
as shown in the simple reversible network (Section~\ref{model:reversible}). Thus, autocatalysis yields an upper bound for the persistent subspace complexity of a network via its total number of ACs ($C(M, R)\leq |\cores|$, Cor.~\ref{cor:bound}). In fact, all non-empty example networks analyzed here contained three ACs and have $C(M, R)\leq 3$. With exception of the simple reversible network, all of them have non-trivial organizations that gained at least one AC with every higher-order level, while their corresponding trivial organizations did not contain an AC at all (Figs.~\ref{fig:self_rep_orgv2}, \ref{fig:mutualcat_hasse}, and~\ref{fig:adenine_hasse}).

Such close connection with stoichiometric autocatalysis relates COT to other frameworks for autocatalytic networks relevant to the origin of life \cite{Blackmond2009, Hordijk2010, Liu2018, Ameta2021}. For instance, closed RAF sets are organizations \cite{Hordijk2018}, every RAF is under reasonable assumptions stoichiometrically autocatalytic \cite{Golnik2026c}, and each non-trivial irreducible RAF contains an autocatalytic core \cite{Golnik2026e}. Unlike RAFs, however, COT does not require every reaction to be explicitly catalyzed \cite{Steel2013}. In this respect, our approach is closely related to seed-dependent autocatalytic systems (SDAS) \cite{Peng2022}, in which seeding a species (e.g., $a$ in the cross-linked catalytic network or $k$ in the adenine' synthesis network) or new ACs shifts a network under flow to a higher-order persistent subspace.

Our approach is not restrictive for investigating chemical networks and abiogenesis \cite{Peng2022}, it can rather be extended to other self-sustaining systems \cite{Heylighen2024}. The main limitation of the approach is its computational cost for large networks. The number of closed inflow sets grows exponentially with the number of species and independent reactions, $|\mathcal{P}(M)| = 2^{|M|} = 2^n$ (Lemma~\ref{lem:min_max_org}), which was reached by the self-replicating network in Section~\ref{model:self-replicators}, so exact computation is currently restricted to small networks. However, for the prebiotic adenine synthesis in Section~\ref{model:Oro}, the computation of organizations was reduced to $90.77\%$ by just considering the closed inflow sets, which implies that the method has the potential to analyze larger networks with greater dependence on reactions. Applying our approach to larger networks would also require heuristics or sampling of inflow sets. Such analyzes are also needed to test whether our observations, in particular the association between $C(M, R)$ and $\cores$, hold beyond the framework and examples studied here.

In conclusion, \textit{persistent subspace complexity} ($C(M,R)$) measures the complexity of a reaction network by the maximum number of organizations it can form under flow. This number is expressed in bits and is determined by computing the organizations for every possible inflow. Altogether, our findings show that it is the number of autocatalytic cores and how they interact among organizations, rather than the number of species or reactions, what truly determine the $C(M,R)$ of a network under flow. Unlike entropy-based measures, which quantify topological features \cite{Morzy2017}, $C(M,R)$ thus reflects how many distinct persistent compositions a network can sustain under flow. Our approach also revealed which inflow species give rise to the highest-order persistent subspaces and which ACs sustain them. Therefore, $C(M,R)$ offers a computable way to compare the behavioral repertoire of self-sustaining open chemical systems.


\section{Data availability}

The datasets generated and analyzed during this study are publicly available in the GitHub repository: \href{https://github.com/Dezamistas/Subspace_Complexity}{Dezamistas/Subspace\_Complexity}.

\section{Code availability}

The underlying code used to perform this study is publicly available in the GitHub repository: \href{https://github.com/Dezamistas/Subspace_Complexity}{Dezamistas/Subspace\_Complexity}.

\section{Acknowledgements}


We thank the European Union Horizon Europe Doctoral Network program under the Marie Skłodowska-Curie Actions for funding this work as part of the Training Alliance for Computational systems chemistry (TACsy) project (grant agreement no. 101072930) to D.A. The funder did not play a role in the design of the study, data collection, analysis, and interpretation of the data, or in the writing of this manuscript. R.G. received funding via the DAAD project 57616814 (SECAI, Zuse School of Embedded Composite AI). Work in the Flamm Lab is supported by the Novo Nordisk Foundation (grant NNF21OC0066551 ``MATOMICS''). The Authors are especially thankful to Nicola Vassena for fruitful discussions on autocatalysis. The Authors also thank the computational support and resources provided by the Department of Computer Science at Friedrich-Schiller University of Jena to carry out this work.

\section{Author contribution}

P.D. and B.I. conceptualized and supervised the research and obtained funding. D.A. developed the mathematical framework and the tool to measure the persistent subspace complexity, performed the computational analyzes and figures, and analyzed all results. I.L.-C. contributed with discussions on the mathematical framework, analysis of data, results, the prebiotic adenine network, the autocatalysis framework, and visualization of figures. R.G. developed the mathematical theory on the connection between stoichiometric autocatalysis and COT, and contributed to the mathematical framework as well as to the section on the analysis of the example networks with respect to stoichiometric autocatalysis. C.F. contributed to the rule-based transformation for the abiotic synthesis of adenine and its corresponding implementation in M\O D. I.L.-C. and D.A. drafted the final version of the manuscript, with the feedback of all co-authors. All authors read, provided feedback on, and approved the final version of the manuscript.

\section{Competing interests}

All authors declare no financial or non-financial competing interests.



\bibliography{sn-bibliography}



\end{document}


\title[Article Title]
{Supplement - Autocatalytic persistent subspaces as drivers of complexity in chemical flow networks}

\author[1,2]{\fnm{Deza} \sur{Amistas}}

\author[3]{\fnm{Irma} \sur{Lozada-Chávez}}

\author[3,4]{\fnm{Richard} \sur{Golnik}}

\author[2]{\fnm{Christoph} \sur{Flamm}}

\author*[1,5]{\fnm{Bashar} \sur{Ibrahim}}

\author*[1]{\fnm{Peter} \sur{Dittrich}}

\affil*[1]{\orgdiv{Department of Computer Science}, \orgname{Friedrich-Schiller University Jena}, \orgaddress{ \city{Jena}, \postcode{07737}, \country{Germany}}}
\affil[2]{\orgdiv{Institute for Theoretical Chemistry}, \orgname{University of Vienna}, \orgaddress{ \city{Vienna}, \postcode{1090},  \country{Austria}}}
\affil[3]{\orgdiv{Bioinformatics Group, Department of Computer Science}
  \orgname{Leipzig University}, \orgaddress{\street{H{\"a}rtelstra{\ss}e 16–18}, \postcode{D-04107} \city{Leipzig}, \country{Germany}}} 
\affil[4]{\orgdiv{Zuse School for Embedded and Composite Artificial Intelligence (SECAI)} \orgaddress{\orgname{Leipzig University}, \postcode{D-04107} \city{Leipzig}, \country{Germany}}}
\affil[5]{\orgdiv{Department of Mathematics \& Natural Sciences and Centre for Applied Mathematics \& Bioinformatics}, \orgname{Gulf University for Science and Technology}, \orgaddress{\city{Hawally}, \postcode{32093},  \country{Kuwait}}}

\affil[*]{bashar.ibrahim@uni-jena.de or peter.dittrich@uni-jena.de}





\maketitle

\tableofcontents
\newpage

A detailed discussion of the software and data processing, along with additional figures and tables, are provided by this supplementary material.

\noindent





\section{Software and data processing}
\label{software}

The tool used to compute the number of organizations under flow conditions is a precompiled binary that identifies sets of molecules that are both closed and self-maintaining (Definition~9). To run the binary, three prerequisite libraries must be installed: \texttt{libxml2-dev}, \texttt{liblpsolve55-dev}, and \texttt{libSBML}. The tool accepts reaction networks encoded in the Systems Biology Markup Language (SBML) format as input.

All preprocessing steps, including network parsing and file format conversion, were implemented in Python and executed through the main script \texttt{subspace\_complexity.ipynb}, specifically its first and second cells, with supporting functions provided in \texttt{Reaction\_Network\_Initiation.ipynb}.

All reaction networks analyzed in this study were either obtained from existing literature or designed specifically for this work. These networks were defined either explicitly as reaction lists or implicitly through reaction rules. Explicit networks were supplied in SBML or plain-text format and describe reactions as transformations of molecular species. In contrast, rule-based networks were specified by sets of molecular graphs and reaction rules and were computationally expanded into explicit reaction lists prior to analysis.

Since the binary only accepts SBML-formatted input files, all reaction networks were converted to \texttt{.xml} format in the third cell of the main script before being passed to the binary in the fourth cell. Although the tool supports multiple SBML levels, SBML Level~3 was used consistently to minimize parsing errors.

\subsection*{Processing of explicit reaction networks}
If an explicit reaction network was provided directly in SBML format, the organizations were computed without executing the third cell of the main script.

If an explicit network was given in plain-text format, it was first parsed and converted into SBML using the third cell of the main script. The script \texttt{subspace\_complexity.ipynb} includes a built-in parser and converter that transforms \texttt{.txt} files into \texttt{.xml} files compliant with SBML Level~3. This step ensured a uniform internal representation of all networks prior to analysis.

\subsection*{Processing of rule-based reaction networks}
For rule-based reaction networks, reactions are not explicitly enumerated but are generated from transformation rules applied to molecular graphs. These networks were expanded using M\O D, a graph-based cheminformatics software package that is particularly suited to represent and analyze chemical reaction networks \cite{Andersen2013a, Andersen2014, Andersen2016, Andersen2019}. Unlike explicitly defined networks, where each reaction is listed a priori, M\O D employs a rule-based approach, based on the Double Push-Out (DPO) formalism \cite{Rozenberg1997} for graph transformation, in which each rule can generate multiple reactions depending on the molecular context. In contrast to the Single Push-Out (SPO) approach \cite{Lowe1993, Konig2020}, the DPO approach has no side effects during rule application, so that transformations are invertible, individual atoms can be tracked, and chemical reactions are allowed to be reversible, in principle. Abstracting reaction mechanisms or entire trajectories into overall rules can also be done with M\O D through algorithms for composing transformation rules \cite{Andersen2014}.

For network expansion, the rule set and molecule set were specified in \texttt{rules.py} and \texttt{mols.py}, respectively. M\O D outputs the expanded network in plain-text format. This output was then loaded into the main script and subsequently parsed and converted into SBML before analysis.

Further instructions on how to download and use the tool are provided on GitHub: \href{https://github.com/Dezamistas/Subspace_Complexity}{Dezamistas/Subspace\_Complexity}.

\section{Identification of autocatalytic cores within a network} \label{sec:workflow}

We are interested in knowing whether and to what extent the subspace persistence and internal dynamics of chemical organizations in a CRN are sustained by the presence of autocatalytic cores. As stated in  Definitions 15 and 16 in the main text, \textbf{autocatalytic cores (AC)} are the smallest possible subnetworks in a reaction network capable of stoichiometric autocatalysis. To that end, we extracted the stoichiometric matrices of the four non-empty networks that we used in this work. We then used the \texttt{autogatito} program (\url{github.com/hollyritch/MRChordlessCircuits}) of Golnik et al. \cite{Golnik2026b, Golnik2026d} and the \texttt{autocatalytic\_cores\_lib} tool (\url{github.com/vblancoOR/autocatatalyticsubnetworks}) of Gagrani et al. \cite{Gagrani2024} to identify the ACs with and without explicit catalysis within the networks analyzed here. 

The definition of \textit{minimal autocatalytic motifs} based on Blokhuis et al. (see Definition 14 in \cite{Blokhuis2020}), which only considers reversible reaction networks without explicit catalysis, is congruent under certain assumptions to the \textit{(exclusively) minimal autocatalytic subnetworks} (MASs) of Gagrani et al. (see Remark 11 and Definition 3.1 in \cite{Gagrani2024}) and to Golnik's definitions of \textit{stoichiometric autocatalytic cores} for irreversible networks without explicit catalysis \cite{Golnik2026a} and including explicit catalysis \cite{Golnik2026b}. Accordingly, we obtained the same results for enumerating ACs across all our CRN examples by using \texttt{autogatito} and \texttt{autocatalytic\_cores\_lib} algorithms. 

The input SBML files used for \texttt{autogatito} can be found on GitHub: \href{https://github.com/Dezamistas/Subspace_Complexity}{Dezamistas/Subspace\_Complexity}. To better represent the explicit catalytic reactions, we have added intermediary species and reactions in the corresponding stoichiometric matrices to find the ACs using the Gagrani's tool. The following are the four stoichiometric matrices that we used:

\[S_{simple\_reversible} = \\
\begin{array}{c@{\hspace{6pt}}c}
& 
\begin{array}{*{20}{c}}
r_1 & r_2 & r_3 & r_4 & r_5 & r_6 & r_7 & r_{7.1} & r_8 & r_{8.1} & r_9 & r_{10} & r_{11} & r_{12} & r_{13} & r_{14} & r_{15} & r_{16} & r_{17} & r_{18}
\end{array}
\\[4pt]
\begin{array}{c}
a \\ b \\ c \\ d \\ e \\ f \\ g \\ m_1
\end{array}
&
\left(
\begin{array}{*{20}{c}}
-2 &  2 &  0 &  0 &  0 &  0 &  0 &  0 &  1 & -1 & -1 &  1 & -1 &  1 &  0 &  0 &  1 & -1 &  0 &  0 \\
 1 & -1 & -1 &  1 &  0 &  0 &  0 &  0 &  0 &  0 &  1 & -1 &  0 &  0 &  0 &  0 &  0 &  0 &  0 &  0 \\
 0 &  0 &  2 & -2 & -2 &  2 & -2 &  2 &  1 & -1 & -1 &  1 &  0 &  0 &  0 &  0 &  0 &  0 & -1 &  1 \\
 0 &  0 &  0 &  0 &  1 & -1 &  0 &  0 &  0 &  0 &  0 &  0 & -1 &  1 &  0 &  0 &  1 & -1 &  0 &  0 \\
 0 &  0 &  0 &  0 &  0 &  0 &  0 &  0 &  0 &  0 &  0 &  0 &  1 & -1 & -1 &  1 &  0 &  0 & -1 &  1 \\
 0 &  0 &  0 &  0 &  0 &  0 &  0 &  0 &  0 &  0 &  0 &  0 &  0 &  0 &  1 & -1 & -1 &  1 &  0 &  0 \\
 0 &  0 &  0 &  0 &  0 &  0 &  0 &  0 &  0 &  0 &  0 &  0 &  0 &  0 &  0 &  0 &  0 &  0 &  2 & -2 \\
 0 &  0 &  0 &  0 &  0 &  0 &  1 & -1 & -1 &  1 &  0 &  0 &  0 &  0 &  0 &  0 &  0 &  0 &  0 &  0
\end{array}
\right)
\end{array} \\
\]

\[S_{self-replicators} =
\begin{array}{c@{\hspace{6pt}}c}
& 
\begin{array}{*{6}{c}}
r_1 & r_{1.1} & r_2 & r_{2.1} & r_3 & r_{3.1}
\end{array}
\\[4pt]
\begin{array}{c}
s \\ a_1 \\ a_2 \\ a_3 \\ m_1 \\ m_2 \\ m_3
\end{array}
&
\left(
\begin{array}{*{6}{c}}
-1 &  0 & -1 &  0 & -1 &  0 \\
-1 &  2 &  0 &  0 &  0 &  0 \\
 0 &  0 & -1 &  2 &  0 &  0 \\
 0 &  0 &  0 &  0 & -1 &  2 \\
 1 & -1 &  0 &  0 &  0 &  0 \\
 0 &  0 &  1 & -1 &  0 &  0 \\
 0 &  0 &  0 &  0 &  1 & -1
\end{array}
\right)
\end{array} \\
\]

\[S_{cross-linked\_catalysis} =
\begin{array}{c@{\hspace{6pt}}c}
& 
\begin{array}{*{11}{c}}
r_1 & r_{1.1} & r_2 & r_{2.1} & r_3 & r_{3.1} & r_4 & r_5 & r_6 & r_{6.1} & r_7
\end{array}
\\[4pt]
\begin{array}{c}
a \\ b \\ c \\ d \\ e \\ m_1 \\ m_2 \\ m_3 \\ m_4
\end{array}
&
\left(
\begin{array}{*{11}{c}}
-1 &  2 & -1 &  0 &  0 &  0 &  0 &  0 & -1 &  1 &  0 \\
-1 &  0 &  0 &  1 & -1 &  0 &  0 &  1 &  0 &  0 &  0 \\
 0 &  0 &  0 &  0 & -1 &  2 & -1 &  0 &  0 &  1 & -1 \\
 0 &  0 & -1 &  1 &  0 &  0 & -1 &  1 &  0 &  0 &  0 \\
 0 &  0 &  0 &  0 &  0 &  0 &  2 & -2 & -1 &  0 &  1 \\
 1 & -1 &  0 &  0 &  0 &  0 &  0 &  0 &  0 &  0 &  0 \\
 0 &  0 &  1 & -1 &  0 &  0 &  0 &  0 &  0 &  0 &  0 \\
 0 &  0 &  0 &  0 &  1 & -1 &  0 &  0 &  0 &  0 &  0 \\
 0 &  0 &  0 &  0 &  0 &  0 &  0 &  0 &  1 & -1 &  0
\end{array}
\right)
\end{array} \\
\]

\[S_{prebiotic\_adenine\_synthesis} =
\begin{array}{c@{\hspace{6pt}}c}
& 
\begin{array}{*{9}{c}}
r_1 & r_2 & r_3 & r_4 & r_5 & r_6 & r_7 & r_8 & r_9
\end{array}
\\[4pt]
\begin{array}{c}
a \\ b \\ c \\ d \\ e \\ f \\ g \\ h \\ i \\ j \\ k
\end{array}
&
\left(
\begin{array}{*{9}{c}}
-2 & -1 &  0 &  0 & -1 &  0 &  0 &  0 &  0 \\
 1 & -1 &  0 &  0 &  0 &  0 &  0 &  0 &  0 \\
 0 &  1 & -1 &  0 &  0 &  0 &  0 &  0 &  0 \\
 0 &  0 &  1 & -1 &  0 &  0 &  0 &  0 &  0 \\
 0 &  0 &  0 &  1 &  0 & -1 &  0 &  0 &  0 \\
 0 &  0 &  0 &  0 &  0 &  1 & -1 &  0 &  0 \\
 0 &  0 &  0 &  0 &  0 &  0 &  1 & -1 &  0 \\
 0 &  0 &  0 &  0 &  1 & -1 &  0 & -1 &  0 \\
 0 &  0 &  0 &  0 &  0 &  0 &  0 &  1 & -1 \\
 0 &  0 &  0 &  0 &  0 &  0 &  0 &  0 &  1 \\
 0 &  0 & -1 & -1 & -1 &  1 &  1 &  1 &  1
\end{array}
\right)
\end{array} \\
\]

\section{Network of self-replicators}\label{apd:self-rep}

The following is the list of the eight organizations produced by the network of self-replicators and the corresponding ACs that sustain such organizations, given the substrate $s$ as an inflow molecule:

\begin{align*}
    \mathcal{O}&((M,R''_{\{s\}})) & &\text{Active ACs} \\
     O_1 &: \{s\} &  & \; \; \; \text{None} \\
     O_2 &: \{s, a_1\} & (\{&a_1\}, \{r_1\}) \\
     O_3 &: \{s, a_2\} & (\{&a_2\}, \{r_2\}) \\
     O_4 &: \{s, a_3\} & (\{&a_3\}, \{r_3\}) \\
     O_5 &: \{s, a_1, a_2\} & \{(\{&a_1\}, \{r_1\}), (\{a_2\}, \{r_2\})\} \\
     O_6 &: \{s, a_1, a_3\} & \{(\{&a_1\}, \{r_1\}), (\{a_3\}, \{r_3\})\} \\
     O_7 &: \{s, a_2, a_3\} & \{(\{&a_2\}, \{r_2\}), (\{a_3\}, \{r_3\})\}  \\
     O_8 &: \{s, a_1, a_2, a_3\} & \{(\{&a_1\}, \{r_1\}), (\{a_2\}, \{r_2\}), (\{a_3\}, \{r_3\})\}  \\
\end{align*}

\section{Network of cross-linked catalysis}\label{apd:cross-linked}

We analyzed a cross-linked catalytic network consisting of five molecules $M=\{a, b, c, d, e\}$ and seven reactions, which involves mutual catalysis among some of its molecular species (Fig. 7 in main text). This network was designed to be mass-conservative. Following Shinar and Feinberg \cite{Shinar2011}, let $M$ denote the set of species in a network, and let $\{W_{*}^{m}\}_{m\in M}$ denote their molecular weights. According to Horn and Jackson \cite{Horn1972}, a reaction network can be said to be mass-conservative if there is some set of positive numbers $\{W_{}^{m}\}_{m\in M}$ such that, for every reaction $y \rightarrow y'$ in the network, we have:

\[
\sum_{m\in M}^{}W^{m}y_{m} = \sum_{m\in M}^{}W^{m}y_{m}^{'},
\]

where $y_{m}$ is the stoichiometric coefficient of species $m$ in the reactant complex $y$, and $y_{m}^{'}$ is its stoichiometric coefficient in the product complex $y'$. Regardless of whether the network is a non-flow or a flow system, we assume that all its molecules are synthesized and degraded over timescales that are much longer than the equilibration timescale of the system \cite{Shinar2011}. Consequently, the total concentration of the reactants equals the total concentration of the products over the equilibration timescale.\\

The following are the three ACs found with both tools that we used using molecule $b$ as an inflow:

\begin{enumerate}
    \item [] $Core \;1: (\{a\}, \{r_1\})$,
    \item [] $Core \;2: (\{c\}, \{r_3\})$, and
    \item [] $Core \;3: (\{c, e\}, \{r_4, r_6\})$.
    \\
\end{enumerate}

Table \ref{tab:Abstract_organization} summarizes all possible inflow combinations, their corresponding closures, the organizations that may form, and the corresponding ACs active in those organizations.

\begin{longtblr}[
  caption = {List of inflow sets, along with their corresponding closure, organizations and active ACs under flow conditions},
  label = {tab:Abstract_organization},
]{
  colspec = {|X[2.5]X[2.5]X[4]X[2.5]|},
  rowhead = 1,
  hlines,
  row{1} = {gray9},
} 
$I \subseteq M$ & $\overline{I}$ & $\mathcal{O}((M,R''_I))$ & Active ACs\\
$\{\}$ & $\{\}$ &  $O_1 : \{\}$ & $None$\\
$\{a\}$ & $\{a\}$ &  $O_1 : \{a\}$ \newline $O_2 : \{a, b, c, d, e\}$ & $None$ \newline $All\;ACs$\\
$\{b\}$ & $\{b\}$ &  $O_1 : \{b\}$ \newline $O_2 : \{a, b\}$ \newline $O_3 : \{b, c, d, e\}$ \newline $O_4 : \{a, b, c, d, e\}$ & $None$ \newline $Core\;1$ \newline $Core\;2$ \newline $All\;ACs$\\
$\{c\} $\newline $\{b, c\}$ \newline $\{c, d\}$ \newline $\{c, e\}$ \newline $\{b, c, d\}$ \newline $\{b, c, e\}$ \newline $\{c, d, e\}$ \newline $\{b, c, d, e\}$ & $\{b, c, d, e\}$ & $O_1 : \{b, c, d, e\}$ \newline $O_2 : \{a, b, c, d, e\}$ & $Core \;2$ \newline $All\;ACs$\\
$\{d\}$ & $\{d\}$ &  $O_1 : \{d\}$ \newline $O_2 : \{a, b, c, d, e\}$ & $None$ \newline $All\;ACs$\\
$\{e\} $\newline $\{b, e\}$ \newline $\{d, e\}$ \newline $\{b, d, e\}$ & $\{b, d, e\}$ & $O_1 : \{b, d, e\}$ \newline $O_2 : \{b, c, d, e\}$ \newline $O_3 : \{a, b, c, d, e\}$ & $None$ \newline $Core\;2$ \newline $All\;ACs$\\
$\{a, b\}$ & $\{a, b\}$ &  $O_1 : \{a, b\}$ \newline $O_2 : \{a, b, c, d, e\}$ & $Core\;1$ \newline $All\;ACs$\\
$\{a, c\}$ \newline $\{a, e\}$ \newline $\{a, b, c\}$ \newline $\{a, c, e\}$ \newline $\{a, d, c\}$ \newline $\{a, b, e\}$ \newline $\{a, d, e\}$ \newline $\{a, b, c, e\}$ \newline $\{a, b, c, d\}$ \newline $\{a, c, d, e\}$ \newline $\{a, b, d, e\}$ \newline $\{a, b, c, d, e\}$  & $\{a, b, c, d, e\}$ & $O_1 : \{a, b, c, d, e\}$ & $All\;ACs$\\   
$\{a, d\}$ \newline $\{a, b, d\}$ & $\{a, b, d\}$ &  $O_1 : \{a, b, d\}$ \newline $O_2 : \{a, b, c, d, e\}$ & $Core\;1$ \newline $All\;ACs$\\
$\{b, d\}$ & $\{b, d\}$ &  $O_1 : \{b, d\}$ \newline $O_2 : \{a, b, d\}$ \newline $O_3 : \{b, c, d, e\}$ \newline $O_4 : \{a, b, c, d, e\}$ & $None$ \newline $Core\;1$ \newline $Core\;2$ \newline $All\;ACs$\\
\end{longtblr}

\section{Network of the prebiotic adenine synthesis}\label{apd:Oro}

We used the HCN model reported by Or\'{o} and colleagues during the 1960's to synthesize adenine under prebiotic conditions \cite{Oro1960, Oro1961a, Oro1962, Ferris1966a, Sanchez1967, Ferris1968}. In the Or\'{o} mechanism, adenine is a condensate of 5 molecules of HCN catalyzed by 4 molecules of NH$_{3}$ through six reactions \cite{Oro1961b}. \textbf{Reaction 1}: condenses HCN under basic conditions to iminoacetonitrile ($b$: IDAN); \textbf{Reaction 2}: aminomalononitrile ($c$: AMN) is formed \emph{via} addition of HCN to IDAN; \textbf{Reaction 3} and \textbf{Reaction 4}: ammonolysis of HCN and AMN to the corresponding amidines, formamidine ($h$) and aminomalondiamidine ($e$); \textbf{Reaction 5}: condensation of aminomalondiamidine with formamidine to yield cyclic 4-amino-5-substituted imidazoles, such as 4-aminoimidazole-5-carboxamidine ($g$: AICAI) or 4-aminoimidazole-5-carboxamide (AICA) or 4-amino-1H-imidazole-5-carbonitrile (AICN); \textbf{Reaction 6}: adenine is formed \emph{via} condensation of (preferably) AICAI with formamidine. 

Figure 9 in the main text shows several experimental studies that have supported Or\'{o}'s mechanism and other prebiotic schemes of adenine's synthesis \cite{Magill1934, Miyakawa2002, Hill2002, Zubay2001, Alves1990, deVries1978, Ferris1978, Sanchez1966, Wippermann1874}. Each reaction in Figure 9 is experimentally supported by the corresponding reference numbers that are listed next.

\begin{itemize}
\setlength{\itemsep}{3pt}
\setlength{\itemindent}{30pt}

    \item[\textbf{s1}] Oró, J. (1961). Mechanism of synthesis of adenine from hydrogen cyanide under possible primitive earth conditions. \textit{Nature} 191(4794):1193–1194.
    
    \item[\textbf{s2}] Oró, J., Kimball, A.P. (1962). Synthesis of purines under possible primitive earth conditions. II. Purine intermediates from hydrogen cyanide. \textit{Arch. Biochem. Biophys.} 96:293–313.
    
    \item[\textbf{s3}] Ferris, J.P., Orgel, L.E. (1966). Studies on prebiotic synthesis. i. aminomalononitrile and 4-amino-5-cyanoimidazole. \textit{J. Am. Chem. Soc.} 88(16):3829–3831.
    
    \item[\textbf{s4}] Sanchez, R.A., Ferris, J.P., Orgel, L.E. (1967). Studies in prebiodc synthesis: ii. synthesis of purine precursors and amino acids from aqueous hydrogen cyanide. \textit{J. Mol. Biol.} 30(2):223–253.
    
    \item[\textbf{s5}] Ferris, J.P., Orgel, L. (1966). An unusual photochemical rearrangement in the synthesis of adenine from hydrogen cyanide1. \textit{J. Am. Chem. Soc.} 88(5):1074–1074.
    
    \item[\textbf{s6}] Hudson, J.S., Eberle, J.F., Vachhani, R.H., Rogers, L.C., Wade, J.H., Krishnamurthy, R., Springsteen, G. (2012). A unified mechanism for abiotic adenine and purine synthesis in formamide. \textit{Angewandte Chemie} 124(21):5224–5227.
    
    \item[\textbf{s7}] Magill, P. (1934). Formamide. \textit{Industrial \& Engineering Chemistry} 26(6):611–614.

    \item[\textbf{s8}] Miyakawa, S., James Cleaves, H., Miller, S.L. (2002). The cold origin of life: A. implications based on the hydrolytic stabilities of hydrogen cyanide and formamide. \textit{Orig. Life Evol. Biosph.} 32(3):195–208. 

    \item[\textbf{s9}] Hill, A., Orgel, L.E. (2002). Synthesis of adenine from HCN tetramer and ammonium formate. \textit{Orig. Life Evol. Biosph.} 32(2):99–102. 

    \item[\textbf{s10}] Zubay, G., Mui, T. (2001). Prebiotic synthesis of nucleotides. \textit{Orig. Life Evol. Biosph.} 31(1):87–102.

    \item[\textbf{s11}] Alves, M.J., Booth, B.L., Proenç, M.F.J. (1990). Synthesis of 5-amino-4-(cyanoformimidoyl)-1 h-imidazole: a reactive intermediate for the synthesis of 6-carbamoyl-1, 2-dihydropurines and 6-carbamoylpurines. \textit{J. Chem. Soc., Perkin Trans. 1} 19(6):1705–1712.

    \item[\textbf{s12}] De Vries, L. (1978). The evidence for generation of dimethylaminocyanocarbene in the thermolysis of dimethylaminomalononitrile. the dimethylamino (dicyano- and cyano) methyl radicals, carbon analogs of the nitroxides. \textit{J. Am. Chem. Soc.} 100(3):926–933.

    \item[\textbf{s13}] Ferris, J., Joshi, P., Edelson, E., Lawless, J. (1978). HCN: A plausible source of purines, pyrimidines and amino acids on the primitive earth. \textit{J. Mol. Evol.} 11(4):293–311.

    \item[\textbf{s14}] Sanchez, R., Ferris, J., Orgel, L.E. (1966). Conditions for purine synthesis: did prebiotic synthesis occur at low temperatures? \textit{Science} 153(3731):72–73.

    \item[\textbf{s15}] Wippermann, R. (1874). Ueber tricyanwasserstoff, eine der blausäure polymere verbindung. \textit{Berichte der deutschen chemischen Gesellschaft} 7(1):767–772.\\
\end{itemize}

We found that the Or\'{o} adenine mechanism can be encoded by only five reaction rules, which were recreated using the software package M\O D \cite{Andersen2016, Andersen2019}. These rules are expressed using depth first search (DFS) line notation (or GraphDFS), a systematic method for encoding molecular structures and transformations \cite{Kleinberg2005}. Although DFS and SMILES (Simplified Molecular Input Line Entry System) \cite{Weininger1988} are similar, DFS differs in its semantics of ring-closures/back-edges. Thus, all atoms are labeled in DFS, with vertex labels enclosed in square brackets, while edge labels (bonds) are specified as follows: ’-’ for a single bond (which can be omitted), '=' for a double bond, '\#' for a triple bond, and '.' for unconnected edges. Unspecified vertices are represented by '*'. 

To understand the transformations within the rules, we also present their corresponding Double Push-Out (DPO) diagrams \cite{Rozenberg1997, Ehrig2006, Andersen2013a}, as implemented in M\O D, which visually illustrate the structural modifications occurring in each reaction rule. A transformation rule $t$ is represented by a span $t = L \xleftarrow[\text{}]{\text{1}} K \xrightarrow[\text{}]{\text{r}} R$ of morphisms in a basic category. The left-hand side (\(L\)) and the right-hand side (\(R\)) of a DPO diagram show the left-hand and right-hand sides of the reaction rule, respectively. The center of the DPO diagram, labeled \(K\), is called "the context" and represents the unchanged part. See M\O D documentation for more details on rule notation and data formats (\href{https://jakobandersen.github.io/mod/formats/index.html}{jakobandersen.github.io/mod/formats}). Accordingly, the five rules of the Or\'{o} adenine mechanism are represented as follows:

\begin{equation*}
    Rule \, 1:  [N]1\#[C]2[H]3.[N]4\#[C]5[H]6 >> [N]1\#[C]2[C]5([H]6)=[N]4[H]3 \\
\end{equation*}

\includegraphics[width = 1\linewidth]{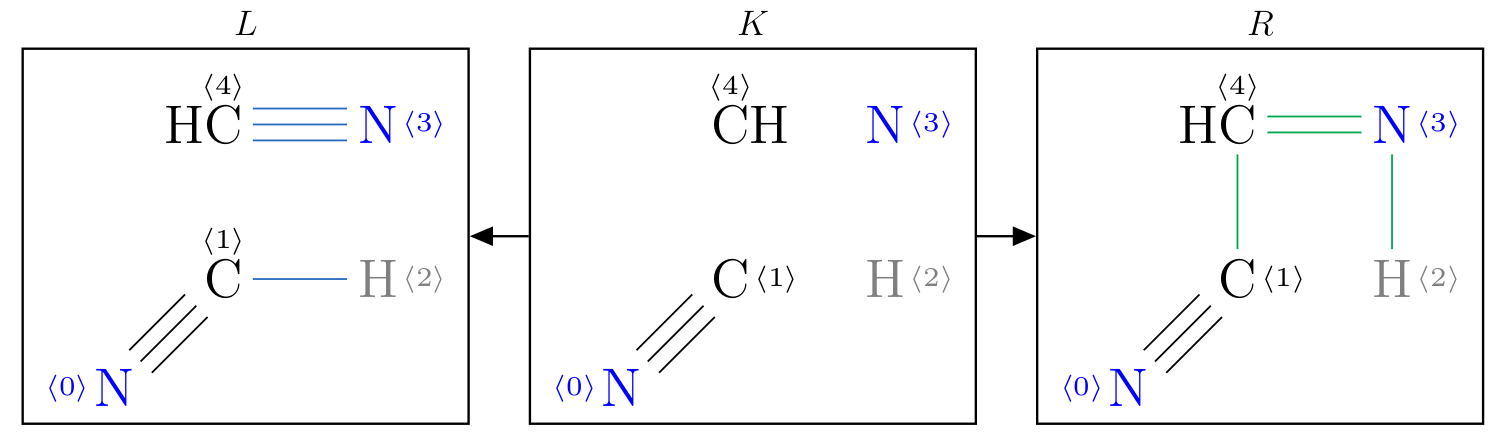}

\begin{align*}
    Rule \, 2:  [N]1\#[C]2[H]3.[N]4([H]6)=&[C]5([*]7)[*]8 \, >> \\
&[N]1\#[C]2[C]5([*]7)([*]8)[N]4([H]6)[H]3 \\   
\end{align*}

\includegraphics[width = 1\linewidth]{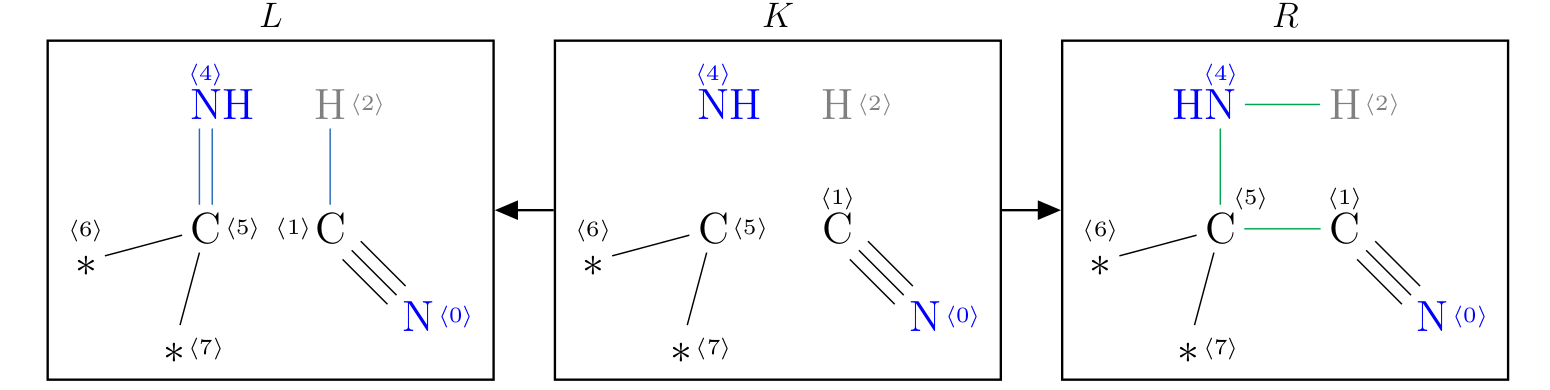}

\begin{equation*}
    Rule \, 3:  [N]1\#[C]2[*]3.[H]4[N]5([*]6)[*]7 >> [H]4[N]1=[C]2([*]3)[N]5([*]6)[*]7 \\   
\end{equation*}

\includegraphics[width = 1\linewidth]{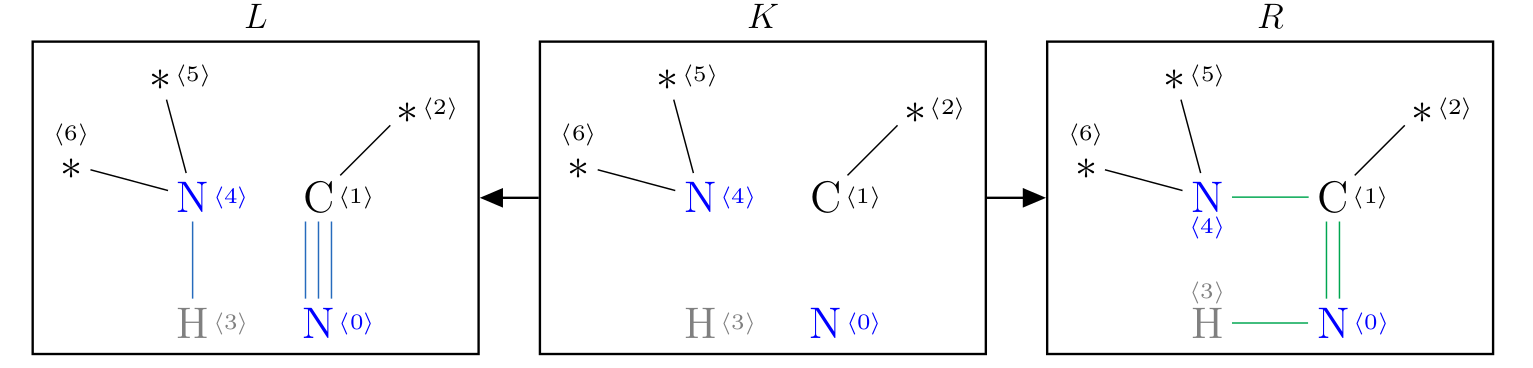}

\begin{align*}
    Rule \, 4:  [H]1[N]2([H]4)[*]3.&[H]5[N]6=[C]7([*]8)[*]9 \, >> \\
    &[*]3[N]2=[C]7([*]8)[*]9.[H]1[N]6([H]4)[H]5 \\  
\end{align*}

\includegraphics[width = 1\linewidth]{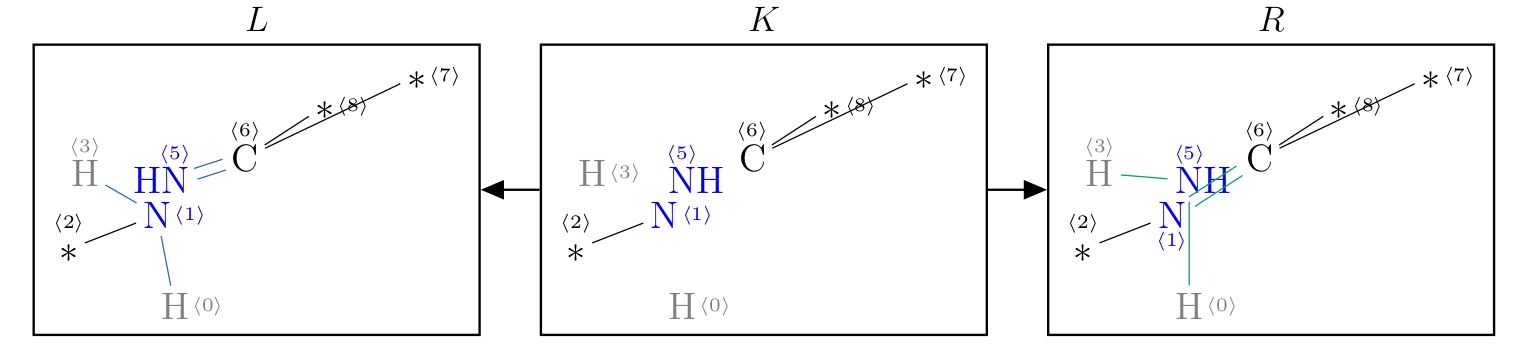}

\begin{align*}
    Rule \, 5:  [*]1[N]2=[C]3([*]8)[C]4([H]5)&([*]6)[*]7 \, >> \\
    &[*]1[N]2([H]5)[C]3([*]8)=[C]4([*]6)[*]7\\   
\end{align*}

\includegraphics[width = 1\linewidth]{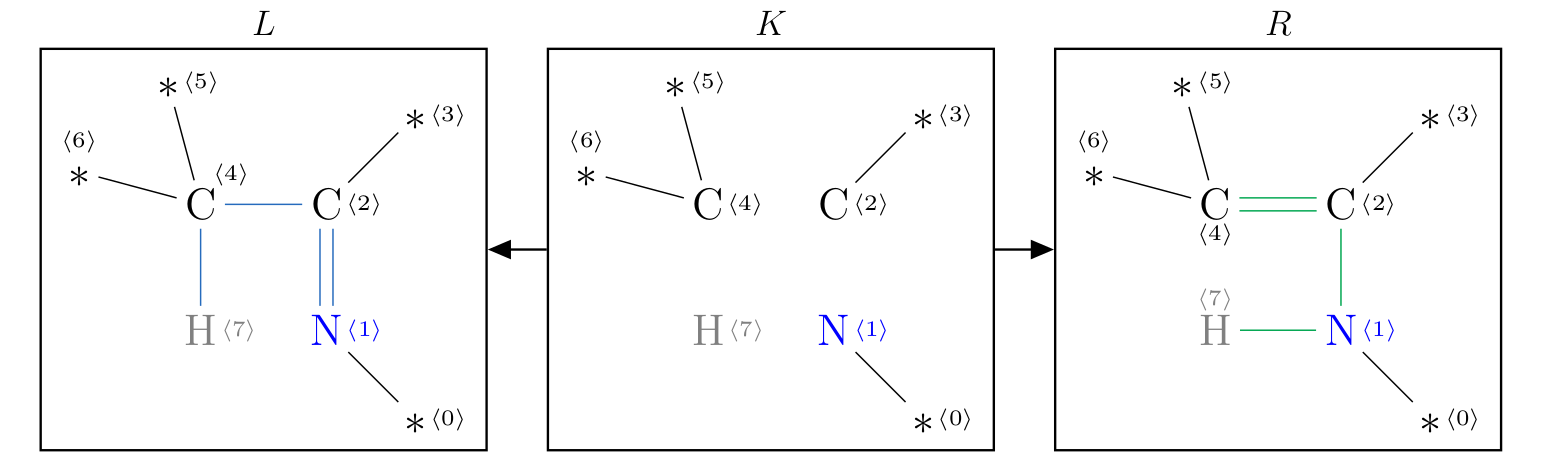}

\hfill \break

To avoid the formation of very large \(HCN\) polymers \cite{Perez2023}, we apply these five rules only once to the starting molecules $HCN$ and $NH_3$. Thus, the reaction network of the Or\'{o} adenine mechanism was found to consist of $|M|=11$ species and $|R|=9$ reactions in a closed system, \emph{i.e.}, without considering any inflow or outflow reactions. As shown in Table \ref{tab:Oro-names}, all 11 species are alphabetically labeled in M\O D for practicality.

\begin{table}[h]
\renewcommand{\arraystretch}{1.2}
  \centering
  \caption{Label correspondence of the 11 species in the Or\'{o} adenine mechanism with their IUPAC names and SMILES notation, as taken from PubChem database (\href{https://pubchem.ncbi.nlm.nih.gov/}{pubchem.ncbi.nlm.nih.gov}).}
  \label{tab:Oro-names}
\begin{tabular}{|c|c|c|c|}
\hline
\textbf{Label} & \textbf{SMILES} & \textbf{IUPAC Name} & \textbf{PubChem CID}\\
\hline
$a$ & C\#N & Hydrogen cyanide (HCN) & 768 \\
$b$ & C(=N)C\#N & Iminoacetonitrile (IDAN) & 14496737 \\
$c$ & C(\#N)C(C\#N)N & Aminomalononitrile (AMN) & 151258 \\
$d$ & C(\#N)C(C(=N)N)N & 2-amino-2-cyanoethanimidamide & 149924722 \\
$e$ & NC(=N)C(N)C(N)=N & 2-aminopropanediimidamide (Aminomalondiamidine) & 14048351 \\
$f$ & NC(=N)C(N)C(N)=NC=N & Imino-substituted diimidamide & - \\
$g$ & NC(=N)C1=C(N)NC=N1 & 5-amino-1H-imidazole-4-carboxamidine (AICAI) & 136203115 \\
$h$ & NC=N & Formamidine & 68047 \\
$i$ & N=CN=C(N)C(=C1N)N=CN1 & Purine precursor (polynitrogen heterocycle) & - \\
$j$ & NC1=NC=NC(=C12)NC=N2 & Adenine & 190 \\
$k$ & N & Ammonia & 222 \\
\hline
\end{tabular}
\end{table}

As we show in the set of reactions below and in Figure 10 in the main text, the nine reactions of the Or\'{o} adenine mechanism were defined by our five rules as follows: reaction 1 was defined by rule 1; reaction 2 was defined by rule 2; reaction 3, 4 and 5 were defined by rule 3; reaction 6, 8 and 9 were defined by rule 4; while reaction 7 was defined by rules 4 and 5, consecutively.

\begin{align*}
  R = \{r_1:\;& 2a \rightarrow b\\
r_2:\;& a+b \rightarrow c\\
r_3:\;& c+k \rightarrow d\\
r_4:\;& d+k \rightarrow e \\
r_5:\;& a+k \rightarrow h \\
r_6:\;& h+e \rightarrow f+k \\
r_7:\;& f \rightarrow g+k \\
r_8:\;& h+g \rightarrow i+k \\
r_9:\;& i \rightarrow j+k\} 
\label{eq:Oro_reactions} 
\end{align*}

As mentioned in the results of this network, we have identified three ACs:

\begin{enumerate}
    \item [] $Core \;1: (\{e, f, k\}, \{r_4, r_6, r_7\})$,
    \item [] $Core \;2: (\{f, h, k\}, \{r_5, r_6, r_7\})$, and
    \item [] $Core \;3: (\{h, i, k\}, \{r_5, r_8, r_9\})$. \\
\end{enumerate}

Table \ref{tab:Oro-organization} shows the complete list of organizations for this model, along with their corresponding active ACs, in which the set of inflows can produce exactly two organizations. \\

\begin{longtblr}[
  caption = {List of inflow sets that can produce two organizations and their corresponding active ACs under flow conditions.},
  label = {tab:Oro-organization},
]{
  colspec = {|X[2.5]X[4]X[2.0]|},
  rowhead = 1,
  hlines,
  row{1} = {gray9},
} 
$I \subseteq M$ & $\mathcal{O}((M,R''_I))$ & Active ACs\\
$\{a, d, g\}$, \newline $\{a, b, d, g\}$, \newline $\{a, c, d, g\}$, \newline $\{a, b, c, d, g\}$
&  $O_1 : \{a, b, c, d, g\}$, \newline$O_2 : \{a, b, c, d, e, f, g, h, i, j, k\}$
& $None$ \newline $All\;ACs$\\
$\{a, d, h\}$, \newline $\{a, b, d, h\}$, \newline $\{a, c, d, h\}$, \newline $\{a, b, c, d, h\}$
&  $O_1 : \{a, b, c, d, h\}$, \newline$O_2 : \{a, b, c, d, e, f, g, h, i, j, k\}$
& $None$ \newline $All\;ACs$\\
$\{a, d\}$, \newline $\{a, b, d\}$, \newline $\{a, c, d\}$, \newline $\{a, b, c, d\}$
&  $O_1 : \{a, b, c, d\}$, \newline$O_2 : \{a, b, c, d, e, f, g, h, i, j, k\}$
& $None$ \newline $All\;ACs$\\
$\{a, g\}$, \newline $\{a, b, g\}$, \newline $\{a, c, g\}$, \newline $\{a, b, c, g\}$
&  $O_1 : \{a, b, c, g\}$, \newline$O_2 : \{a, b, c, d, e, f, g, h, i, j, k\}$
& $None$ \newline $All\;ACs$\\
$\{a, h\}$, \newline $\{a, b, h\}$, \newline $\{a, c, h\}$, \newline $\{a, b, c, h\}$
&  $O_1 : \{a, b, c, h\}$, \newline$O_2 : \{a, b, c, d, e, f, g, h, i, j, k\}$
& $None$ \newline $All\;ACs$\\
$\{a, d, e, g\}$, \newline $\{a, b, d, e, g\}$, \newline $\{a, c, d, e, g\}$, \newline $\{a, b, c, d, e, g\}$
&  $O_1 : \{a, b, c, d, e, g\}$, \newline$O_2 : \{a, b, c, d, e, f, g, h, i, j, k\}$
& $None$ \newline $All\;ACs$\\
$\{a, d, e\}$, \newline $\{a, b, d, e\}$, \newline $\{a, c, d, e\}$, \newline $\{a, b, c, d, e\}$
&  $O_1 : \{a, b, c, d, e\}$, \newline$O_2 : \{a, b, c, d, e, f, g, h, i, j, k\}$
& $None$ \newline $All\;ACs$\\
$\{a, e, g\}$, \newline $\{a, b, e, g\}$, \newline $\{a, c, e, g\}$, \newline $\{a, b, c, e, g\}$
&  $O_1 : \{a, b, c, e, g\}$, \newline$O_2 : \{a, b, c, d, e, f, g, h, i, j, k\}$
& $None$ \newline $All\;ACs$\\
$\{a, e\}$, \newline $\{a, b, e\}$, \newline $\{a, c, e\}$, \newline $\{a, b, c, e\}$
&  $O_1 : \{a, b, c, e\}$, \newline$O_2 : \{a, b, c, d, e, f, g, h, i, j, k\}$
& $None$ \newline $All\;ACs$\\
$\{a, d, e, g, j\}$, \newline $\{a, b, d, e, g, j\}$, \newline $\{a, c, d, e, g, j\}$, \newline $\{a, b, c, d, e, g, j\}$
&  $O_1 : \{a, b, c, d, e, g, j\}$, \newline$O_2 : \{a, b, c, d, e, f, g, h, i, j, k\}$
& $None$ \newline $All\;ACs$\\
$\{a, d, e, j\}$, \newline $\{a, b, d, e, j\}$, \newline $\{a, c, d, e, j\}$, \newline $\{a, b, c, d, e, j\}$
&  $O_1 : \{a, b, c, d, e, j\}$, \newline$O_2 : \{a, b, c, d, e, f, g, h, i, j, k\}$
& $None$ \newline $All\;ACs$\\
$\{a, e, g, j\}$, \newline $\{a, b, e, g, j\}$, \newline $\{a, c, e, g, j\}$, \newline $\{a, b, c, e, g, j\}$
&  $O_1 : \{a, b, c, e, g, j\}$, \newline$O_2 : \{a, b, c, d, e, f, g, h, i, j, k\}$
& $None$ \newline $All\;ACs$\\
$\{a, e, j\}$, \newline $\{a, b, e, j\}$, \newline $\{a, c, e, j\}$, \newline $\{a, b, c, e, j\}$
&  $O_1 : \{a, b, c, e, j\}$, \newline$O_2 : \{a, b, c, d, e, f, g, h, i, j, k\}$
& $None$ \newline $All\;ACs$\\
$\{a, d, g, j\}$, \newline $\{a, b, d, g, j\}$, \newline $\{a, c, d, g, j\}$, \newline $\{a, b, c, d, g, j\}$
&  $O_1 : \{a, b, c, d, g, j\}$, \newline$O_2 : \{a, b, c, d, e, f, g, h, i, j, k\}$
& $None$ \newline $All\;ACs$\\
$\{a, d, j\}$, \newline $\{a, b, d, j\}$, \newline $\{a, c, d, j\}$, \newline $\{a, b, c, d, j\}$
&  $O_1 : \{a, b, c, d, j\}$, \newline$O_2 : \{a, b, c, d, e, f, g, h, i, j, k\}$
& $None$ \newline $All\;ACs$\\
$\{a, d, h, j\}$, \newline $\{a, b, d, h, j\}$, \newline $\{a, c, d, h, j\}$, \newline $\{a, b, c, d, h, j\}$
&  $O_1 : \{a, b, c, d, h, j\}$, \newline$O_2 : \{a, b, c, d, e, f, g, h, i, j, k\}$
& $None$ \newline $All\;ACs$\\
$\{a, g, j\}$, \newline $\{a, b, g, j\}$, \newline $\{a, c, g, j\}$, \newline $\{a, b, c, g, j\}$
&  $O_1 : \{a, b, c, g, j\}$, \newline$O_2 : \{a, b, c, d, e, f, g, h, i, j, k\}$
& $None$ \newline $All\;ACs$\\
$\{a, h, j\}$, \newline $\{a, b, h, j\}$, \newline $\{a, c, h, j\}$, \newline $\{a, b, c, h, j\}$
&  $O_1 : \{a, b, c, h, j\}$, \newline$O_2 : \{a, b, c, d, e, f, g, h, i, j, k\}$
& $None$ \newline $All\;ACs$\\
$\{b, d, h\}$ 
&  $O_1 : \{b, d, h\}$, \newline$O_2 : \{b, d, e, f, g, h, i, j, k\}$
& $None$ \newline $Core\;1$\\
$\{b, c, d, h\}$ 
&  $O_1 : \{b, c, d, h\}$, \newline$O_2 : \{b, c, d, e, f, g, h, i, j, k\}$
& $None$ \newline $Core\;1$\\
$\{b, c, h\}$ 
&  $O_1 : \{b, c, h\}$, \newline$O_2 : \{b, c, d, e, f, g, h, i, j, k\}$
& $None$ \newline $Core\;1$\\
$\{c, d, h\}$ 
&  $O_1 : \{c, d, h\}$, \newline$O_2 : \{c, d, e, f, g, h, i, j, k\}$
& $None$ \newline $Core\;1$\\
$\{c, h\}$ 
&  $O_1 : \{c, h\}$, \newline$O_2 : \{c, d, e, f, g, h, i, j, k\}$
& $None$ \newline $Core\;1$\\
$\{b, c, h, j\}$ 
&  $O_1 : \{b, c, h, j\}$, \newline$O_2 : \{b, c, d, e, f, g, h, i, j, k\}$
& $None$ \newline $Core\;1$\\
$\{c, d, h, j\}$ 
&  $O_1 : \{c, d, h, j\}$, \newline$O_2 : \{c, d, e, f, g, h, i, j, k\}$
& $None$ \newline $Core\;1$\\
$\{b, c, d, h, j\}$ 
&  $O_1 : \{b, c, d, h, j\}$, \newline$O_2 : \{b, c, d, e, f, g, h, i, j, k\}$
& $None$ \newline $Core\;1$\\
$\{d, h\}$ 
&  $O_1 : \{d, h\}$, \newline$O_2 : \{d, e, f, g, h, i, j, k\}$
& $None$ \newline $Core\;1$\\
$\{c, h, j\}$ 
&  $O_1 : \{c, h, j\}$, \newline$O_2 : \{c, d, e, f, g, h, i, j, k\}$
& $None$ \newline $Core\;1$\\
$\{d, h, j\}$ 
&  $O_1 : \{d, h, j\}$, \newline$O_2 : \{d, e, f, g, h, i, j, k\}$
& $None$ \newline $Core\;1$\\
$\{b, d, h, j\}$ 
&  $O_1 : \{b, d, h, j\}$, \newline$O_2 : \{b, d, e, f, g, h, i, j, k\}$
& $None$ \newline $Core\;1$\\

\end{longtblr}

\section{Persistent subspace complexity under non-flow conditions}
\label{ComplNonFlow}



Although the focus of this work is to measure the persistent subspace complexity of a network under flow conditions, an analogous definition for the complexity measure in non-flow networks ($\nonflow$) is the following.\\

\begin{definition}\label{def:non-flow}
Let $(M,R)$ be a reaction network. Then the complexity measure is defined as:
    \[C(M,R)_{\nonflow} \coloneqq log_2\Big(| \mathcal{O}((M,R))|\Big) \text{ bits}.\] \\
\end{definition}

However, it is important to note that high subspace complexity in a $\nonflow$ network does not necessarily correspond to a functionally rich behavior. In particular, whenever there is no constant flux in the system, a large number of organizations may form from combinations of molecules that are non-reactive (Definition 14 in the main text). This is especially observed in large networks, where many subsets of $M$ can form an organization simply because no reactions are enabled, rather than due to a meaningful dynamic structure. As a result, the measured subspace complexity of a $\nonflow$ network by Definition~\ref{def:non-flow} may be filled by non-reactive and/or trivial organizations (see Definitions~10 and 14 and Corollary 2 in the main text), which may not accurately reflect the network's functional dynamics.

\section{'Cycle' definition \emph{sensu} Kreyssig et al. \cite{Kreyssig2012}}

\begin{definition}[Kreyssig et al. \cite{Kreyssig2012}]
    Given a reaction network $(M,R)$, we say that $m_1 \in M$ is \textbf{directly-causally connected} to $m_2 \in M$ if there exists a reaction $(l,r) \in R$ such that
\[m_1\in supp(l,r) \; and \; m_2\in prod(l,r),\]
i.e., $m_1$ appears in the reactant side and $m_2$ appears in the product side of the reaction.
In this case, we write $m_1m_2$. \\
\end{definition}

\begin{definition}[Kreyssig et al. \cite{Kreyssig2012}]\label{def:cyc}
     A reaction network $(M,R)$ is said to contain a \textbf{cycle} if $\exists \; (m_1, m_2, ..., m_k) \in M$ such that $m_1m_2...m_km_1,$ for $k \geq 1$. \\
\end{definition}





\bibliography{sn-bibliography}